# How does food system diversification influence the impacts of crop yield shocks? A global Computable General Equilibrium analysis[1]

Pablo de la Vega[2] and Wolfgang Britz[3]

## Abstract

Crop yield volatility matters from different perspectives, for instance, as a driver of volatility of real income or of nutrient supply. These spillovers can be dampened by measures at the three relevant scales of production, such as diversifying crop shares, of markets, such as greater integration into world markets, and of diets, such as a more diversified diet. We conduct a global analysis based on observed yield changes from the last four decades to quantify yield variability, using FAOSTAT data. To quantify their impacts, we use the observed yield changes for each year as a shock to the output of crops in a global Computable General Equilibrium model with high regional detail (around 130 countries or regions) and around 80 agri-food sectors. To measure the impact of diversification, we regress simulated changes of two key outcome metrics, namely real GDP and calorie supply, both on the shocks and on diversification metric at the production, market, and diet scale, considering their interaction terms. By estimating conditional marginal effects of the diversification metrics, we find both stabilizing or amplifying roles depending on the origin of the shock - domestic yield shocks versus import price shocks, the impact metric, and the scale at which diversification occurs. Our findings demonstrate that food system resilience requires coordinated diversification across production, trade, and diets.

[1] This research was supported by Project CRC 1780: Food System Diversification for Sustainable Nutrition (FoodDiverse).

[2] Institute for Food and Resource Economics, University of Bonn, Nussallee 19, D-53115 Bonn, Germany. Email: pdelaveg@uni-bonn.de. This is the corresponding author.

[3] Institute for Food and Resource Economics, University of Bonn, Nussallee 19, D-53115 Bonn, Germany. Email: wolfgang.britz@irl.uni-bonn.de

# 1. Background

The global food system faces multiple and unprecedented challenges. During the past decades, a larger share of the increase of global agricultural production was driven by intensification and crop specialization in a more interconnected world, at the expense of less diversified crop systems and diets, higher proliferation of pests and diseases, and soil degradation (Dwivedi et al., 2017; Bowles et al., 2020; Mihrete and Mihretu, 2025). Climate change, soil degradation, pests, and groundwater depletion increase crop yield variability, compromising food security and economic growth (Lin, 2011; Hertel, 2015; Baldos and Hertel, 2015; Dwivedi et al., 2017). The $21^{st}$ century has witnessed global economic crises, the COVID-19 pandemic, and wars that have further threatened agricultural production and related global supply chains (FAO, 2009; FAO, 2021; FAO, 2022; Barel-Shaked and Buda, 2025; Mihrete and Mihretu, 2025). Crop specialization and the globalization of trade, which made it possible to capitalize on comparative advantages and economies of scale, also increased the vulnerability of farmers and consumers to global shocks (Mamassi et al., 2026). Low-income food-deficit economies are the most vulnerable to global food price spikes (Neik et al., 2023).

In the face of the aforementioned challenges, authors propose food system diversification as a strategy to build resilience of global food systems (Lin, 20111; Neik et al., 2023; Mihrete and Mihretu, 2025). Diversification can occur at three interacting scales: primary production, markets, and diets. Most existing studies examine how single diversification dimensions affect outcomes such as crop yields, crop income, or food supply, often with a focus on specific regions or even production systems. Evidence on how diversification at different scales operates simultaneously to mediate the impacts of domestic and global shocks is much scarcer.

At the *primary production scale*, crop systems can be specialized in one or a few crops or can cultivate a wide variety of crops, i.e., being more diversified.[4] Crop specialization can foster yields and income, due to economies of scale, but also increases the exposure to crop-idiosyncratic domestic and global shocks. Crop diversification acts as an important measure to reduce such risks (Birthal and Hazrana, 2019; Bozzola and Smale, 2020; Fabri et al., 2024; Mihrete and Mihretu, 2025).

At the *market scale,* we can distinguish between diversification of sourcing scale and marketing. With regard to *sourcing*, food systems can focus on domestic production (i.e., self-sufficiency) or on imports. Related to this, with regard to *marketing*, economies can focus on domestic sales or on exports. A higher integration into global markets can dampen impacts of domestic idiosyncratic shocks, while at the same time increasing the exposure to changes in global market prices (Baldos and Hertel, 2015; Dalheimer, 2026). On the contrary, higher self-sufficiency can enhance resilience during global shocks, but at the expense of inefficient resource allocation and foregone trade benefits (Barel-Shaked and Buda, 2025). Therefore, at the market scale, from a risk-diversification perspective, a more diversified food system would balance these factors, i.e., ensuring sufficient food through both domestic production and imports, and selling its production to both the domestic and the export markets.

Finally, at the household’s *diet scale*, it can be concentrated on a few individual products or more diversified, consuming various products in more equal shares. Diversified diets can help mitigate the effects of price fluctuations in specific products on purchasing power and the availability of nutrients, but they can also lead to a heavy reliance on imports if domestic production is insufficient to guarantee supply.

This study addresses the gap regarding how diversification at different scales operates simultaneously to mediate the impacts of domestic and global shocks by evaluating how diversification across primary production, markets, and household diets conditions both macroeconomic and nutritional responses to domestic yield shocks and import price shocks. To do so, we combine global data work to quantify yield shocks, Computable General Equilibrium (CGE) modelling to quantify their impacts, and econometric analysis of how diversification conditions the impact of the shocks. By mapping these conditional responses across the full distribution of structural indicators, we provide a unified framework for identifying food system diversification synergies and trade-offs.

[4] There are different forms and scales of crop diversification: spatial, temporal, and genetic (Mihrete and Mihretu, 2025).

The rest of this paper is organized as follows. Section 2 performs a literature review. Section 3 describes the data, the shocks, the model, the impact and diversification metrics, and the statistical analysis. Section 4 presents the main results, while Section 5 discusses them and Section 6 concludes.

# 2. Literature Review

## 2.1 The role of diversification

Despite widespread policy advocacy for food system diversification as a strategy to build resilience against climate and market disruptions, empirical evidence on how diversification operates simultaneously across the three scales of production, markets and diets remains fragmented. Most existing studies examine single dimensions in isolation, particularly crop diversification.

By using household surveys from eight developing economies, Pellegrini and Tasciotti (2014) find positive effects of the number of food crops produced by rural households, a measure of crop diversification, on dietary diversity and crop income, both crucial for households that produce for their own consumption needs. By using country-annual yield data for 91 economies, Renard and Tilman (2019) find that crop diversity is positively associated with increased stability of total harvest. Bowles et al. (2020) find that crop rotation (i.e., diversifying crops through time) increases maize yields over time in North America, including during drought times. Vernooy (2022) performs an extensive literature review and finds ample evidence of positive effects of crop diversification on yields, household income, food security, water management, among others. Similar results have been found for Namibia (Mulwa and Visser, 2020) and Ghana (Frempong et al., 2023). Bozzola and Smale (2020) find that crop diversification increases crop income and reduces income risks in rural households in Kenya. In a panel of Italian farms, Fabri et al. (2024) find that specialization increases income whilst crop specialization reduces income risk most effectively, but the risk-reduction effect of diversification occurs up to a certain degree of diversification; then it reverses, so there is an ‘optimal’ diversification level that minimizes income risks. In addition, they do not find any particular benefit in reducing risk from climate shocks. By using panel data models at the district level for India, Birthal and Hazrana (2019) find that crop diversification, measured by a Simpson index of crop area, is an important adaptation measure against climate shocks. In a sample of smallholders in Ethiopia, Getnet et al. (2026) find that both crop rotation and intercropping reduce the impact of droughts on production, income and food security, the latter showing the most consistent moderating effects, whilst crop rotation has the clearest effect on lower food insecurity.

Combining a parsimonious global model with crop yield projections, Baldos and Hertel (2015) analyze impacts of future crop yield impacts under climate change scenarios and their interaction with trade. They find that import barriers increase the range of malnutrition outcomes (particularly the adverse impacts), highlighting the role of trade integration in mitigating food security impacts of climate change. Barel-Shaked and Buda (2025) analyze food self-sufficiency among OECD countries. They find that rich European countries tend to show low self-sufficiency, relying more on imports, while the opposite is true for less prosperous economies, which, according to the authors, can function as a resilience strategy in the face of global crises. Dalheimer (2026) uses bilateral data for 188 economies and estimates the effect of import and export diversification on food price volatility. They find that more balanced and diversified import portfolios are associated with lower food price volatility, whereas export diversification plays a more limited role. Salman et al. (2026) find that crop diversification and market participation partially absorb the impact of climate, price spikes, and household idiosyncratic shocks on food security in Bangladesh.

## 2.2 Defining the shocks and modelling the impacts

The use of CGE modelling to assess the impacts of crop yield changes is a rather established approach (Nelson et al. 2014a, 2014b, Wiebe et al., 2015; Moore et al., 2017), but we see a gap in the literature in multiple respects. First, many studies are forward-looking, focusing on the impact of future changes in crop yields using yield changes simulated based on the combination of climate and crop growth models (Müller et al., 2010; Rosenzweig et al., 2014; Baldos and Hertel, 2015). But crop growth models, especially those used for global assessments, are driven only by climate change and miss other important stressors affecting yield, such as plant diseases and pests (Dwivedi et al., 2017; Bowles et al., 2020; Mihrete and Mihretu, 2025). Moreover, crop yields can also be influenced by price peaks in input markets, for instance, of fertilizers, pesticides, and fuels (Albers et al., 2017). In extraordinary circumstances, such as wars or after far-reaching disasters, farmers might also be unable to procure yield-increasing or stabilizing inputs (FAO, 2009; FAO, 2021; FAO, 2022). Moreover, many global studies focus on the same major crops, either using their yield volatility as a proxy for the yield volatility of other crops or neglecting other crops completely (cf. Baldos and Hertel, 2015).

Second, many studies first estimate crop yield distributions from observed or projected yields and then conduct Monte-Carlo analysis using these distributions. This is challenging for our global analysis with many crops, as yields are correlated across crops and space. In many of the studies, changes in potential yield –water–limited or not– are used as proxies for changes in realized yields (van Wart et al., 2013). Crop stressors can only reduce maximal achievable yields and not increase them, making the distribution of potential yields, water-limited or not, rather skewed (van Wart et al., 2013), excluding the use of simple distributions (Ker and Tolhurst, 2019; Ramirez et al., 2003; Conradt et al., 2015). Against this background, our study is rather unique in working with empirical realized yields globally for all crops covered by FAO statistics and covering 130 countries and regions instead of drawing on distributions of future potential yields.

Third, where CGE models are used in studies (Moore et al., 2017), the authors seem to assume that the shocks are known beforehand, as medium-to-long-term closures are used. This makes sense if the focus is on the impacts of shifts in the mean of yields, and not on their higher moments. Few studies, such as Gohin (2019), take into account that farmers allocate resources based on expected and not realized yields. Our model is specifically set up and parameterized for short-run analysis, such as by fixing the land allocation.

Fourth, relating yield volatility to sustainability indicators such as income or nutrient intakes based on observations faces the challenge that many other drivers influence these indicators. Examples are changes in technology and productivity, preferences and demographics, or business cycles, wars, or disasters. To disentangle the sole impact of yield volatility from other drivers, long time series of these drivers would be needed. But many of them cannot be directly observed. We instead use a global economic model to quantify the relation between crop yield shocks and indicators of interest. This allows to keep all other drivers besides the crop yields fixed. This approach is rather common for ex-ante analysis (Goebel and Britz, 2025).

# 3. Methodology

## Overview

In order to quantify how diversification of the food system at the level of primary production, markets, and diets conditions the impacts of yield variability, we shock our global CGE model with output changes of crops. These shocks reflect observed yield changes at the country or country-aggregate level. They are derived from the FAO production statistics from 1978 to 2022, detrended based on a five-year moving average. Figure 1 gives an overview of the overall process, where regions refer to both single countries or aggregates thereof.

**Figure 1: Overview of methodology**

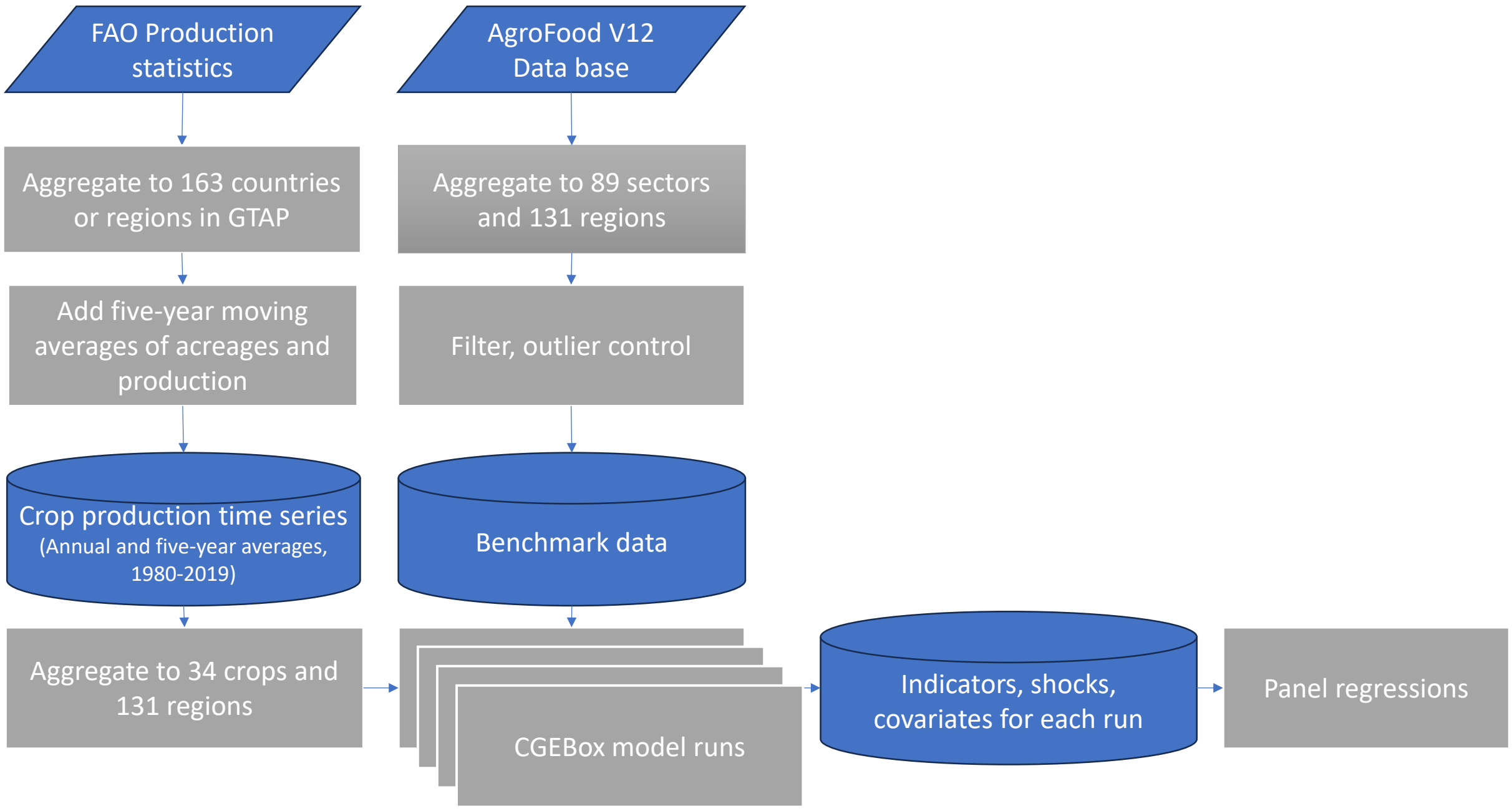

Notes: Own elaboration

The yield changes of each of the forty observed years relative to their five-year moving average (1980-2019) at the level of the 131 model regions and the 34 crops define a shock for the CGE model. The CGE model quantifies, for each shock, the impact on our outcome metrics, real GDP and calorie supply, and subsequent statistical analysis relates the change in the outcome metrics to the shocks and diversification metrics at production, market, and diet scale.

## 3.1 Database

We depart from the AGRIFOODV12 database (Britz, 2026) that disaggregates the GTAP V12 database (Aguiar et al., 2025) to high detail for agriculture and food, drawing on the Supply Utilization Accounts of FAOSTAT. This dataset offers high detail both for primary agriculture and processed food products and covers all UN member countries. It allows to break down 13 agri-food sectors from the GTAP database to 77 sectors. As we focus on crop yield impacts, we don’t use the full detail of this database. Specifically, we re-aggregate the high detail for animal herds, dairy and meat back to the detail of the GTAP database. This reflects that we don’t have information on changes in grassland yields or details on grazing area by type of animal. Our analysis will, however, reflect how yields impact the availability of crops from arable land used directly for feeding or indirectly through their conversion to concentrate feed. Equally, to reduce computational issues, we aggregate sectors without strong downward or upward links to agriculture (fossil fuel extraction, some chemical sectors – rubber and plastics, basis pharmaceuticals -, metals, rest of manufacturing and a larger part of the service sectors). This leaves us with 89 products. As processing of oilseeds (soy, rape, sunflower, groundnut) to cakes and oils is depicted by four multi-output sectors, the database covers 84 sectors.

The database covers originally 163 regions worldwide, of which 145 are individual countries and the remaining 18 refer to single countries or aggregates thereof with rather uncertain data. For our analysis, we aggregate the database to 131 single countries or regions. Mostly, any country with more than 10 million inhabitants is depicted individually. Smaller countries are either grouped or aggregated with a neighboring larger one. There are two reasons not to use the full regional database detail. First, rounding or using minimal thresholds in statistics for acreages and production can generate artificial volatility in reported yields, i.e., production divided by acreage. The smaller the reporting base, the greater the impact on observed yield volatility. These cases tend to increase the smaller the country. Second, aggregating the model regions with uncertain data is likely to reduce problems related to data quality. We will call in the following a country or aggregate of countries in our database a model region. And third, solving a global model with high regional and product/sector detail under partially quite large yield shocks poses computational challenges, as smaller countries can introduce quite small Jacobian entries into equations. Note here that the mentioned studies based on GTAP rely on the standard database with 6 crops and 7 other agri-food products compared to around 60 agri-food products in our analysis. Drawing on the data driver of CGEBox, we filter out tiny cost, expenditure, production, and trade shares with a filter tolerance of 1.E-4% and employ a statistical outlier control for intermediate input cost shares.

## 3.2 Defining the shocks

Monte-Carlo analysis drawing on parametric distributions of yields is widely used for stochastic analysis, including with economic models. But a combined analysis for many crops at global scale faces the challenge of reflecting the covariances of yields both across crops and space. We therefore refrain from estimating yield distributions, and instead input observed yield shocks from the last four decades into our model. The CGE model’s database is reported in US dollars for the benchmark year 2023. In order to port the physical yield changes to the CGE model, they are expressed as a relative change, which requires a comparison base. Instead of econometrically estimating trend functions, we instead use five-year moving averages to define yield trends. This has the advantage of being robust even if time series are short or showing non-linear developments over time. Specifically, we aggregate harvested areas and production quantities from FAOSTAT to the 34 crop activities and 131 model regions of our database and define five-year moving averages for those two items. Next, we define yields for the original and moving-average time series, defined as physical production divided by harvested area. Dividing the yearly observed yield of a crop and region by its five-year moving average defines our productivity shocks. They are applied to the sectoral output of the CGE model.

We detect outliers in the FAO production statistics based on two consecutive tests. First, we applied a traditional structural break test (Bai & Perron, 1998; 2003) to the variables area and production at the country-product level. These tests typically identified around 3,500 breaks (2.2 per cent of the entire data set). Secondly, we applied a manual method for detecting outliers at the product level, which looks for deviations from the product-level global mean and standard deviation. This method identified outliers at a 95 per cent significance level and based on z-scores greater than 5. This step detects around 500 outliers (0.25 per cent of the entire dataset). Considering only those country-product cases that are breaks/outliers under all methods, we obtained ten cases. These cases could involve a typical outlier case, such as for Groundnut production in Costa Rica in 1995 (see Panel A in Figure 2). We excluded these observations by not introducing deviations for a crop and country in that year. They could also refer to a typical structural break case, such as for potato production in Bosnia and Herzegovina in 1992 (see Panel B in Figure 2), in which case we exclude previous observations by not introducing deviations for a crop and country in those years.

**Figure 2: Outliers/Breaks examples**

**Panel A:**
**Typical Outlier case:**
**Groundnut production in Costa Rica**

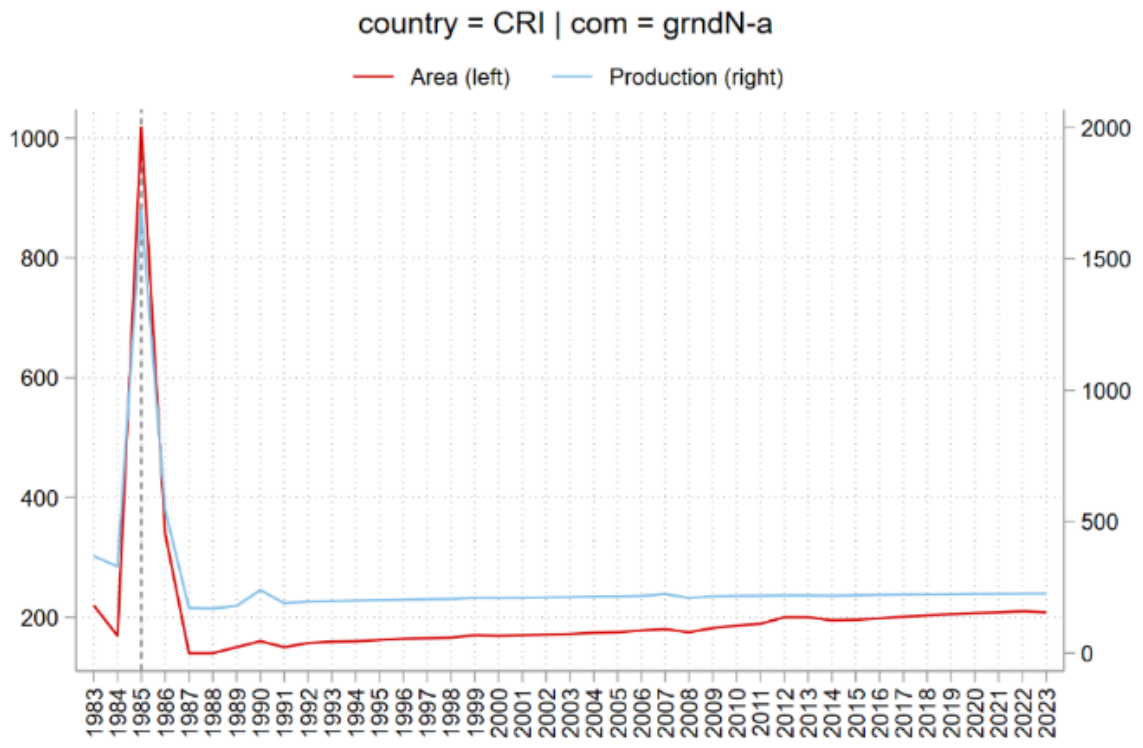

**Panel B:**
**Structural break case:**
**Potato production in Bosnia and Herzegovina**

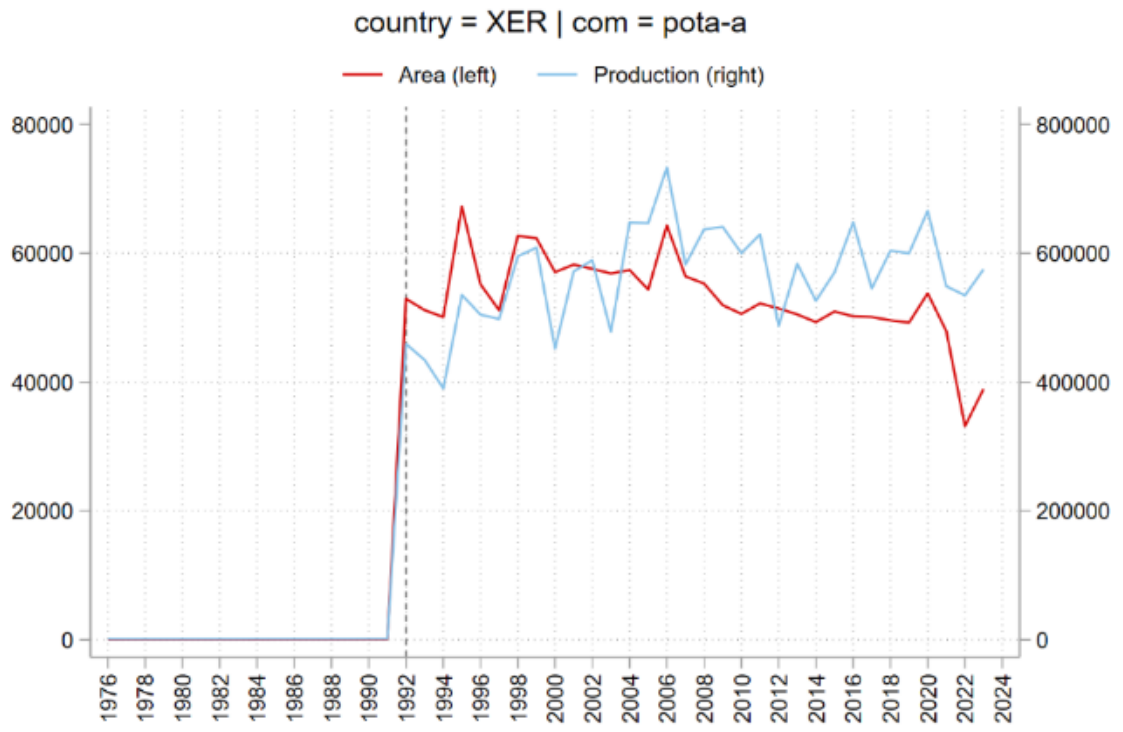

Notes: Own elaboration.

## 3.3 CGE Model set-up

We depart from the GTAP Standard model Version 7 by Van der Mensbrugghe (2018) coded in GAMS and add detailed multi-level nestings in the production and final demand systems based on Constant-Elasticity-of-Substitution (CES) composites with a focus on the food system (De la Vega and Britz, 2026), drawing on the modular and flexible modelling platform CGEBox (Britz and Van der Mensbrugghe, 2018). Specifically, we consider 23 different CES nests in the production functions, of which up to 12 can be found in a single activity, and 22 CES nests under the top-level demand functions for the final demanders. For crop sectors, nestings are reduced to the layout of the GTAP standard model with a value-added and intermediate demand composite. For the latter, Leontief relations are used. We retain some minimal substitution elasticity between the two composites with a value of 0.05. This allows the model to adjust to some minor degree the relation between primary factor and intermediate input use. This is important to maintain feasibility under larger shocks, as the primary input use is fixed as discussed next.

We assume that the yield shocks are not expected by the agents. Accordingly, farmers, for instance, will have already decided on their crop allocation based on expected yields when they experience the shock. We therefore chose a short-run closure where capital and labor markets are segmented in three groups without exchanges: non-agricultural activities, livestock and crops. For the crop segment, all factors are immobile such that allocation of land, capital and labor to crops cannot be changed. This ensures that the yield shocks provoke the same relative change in crop output. For the two other segments, transformation elasticities are set to 0.1 with the exception of natural resources (fish stocks, mines etc.) considered as immobile. The small transformation elasticity of 0.1 allows for some minimal adjustments, for instance, sugar or rice processing could react to reduced domestic or import supply of their crop inputs by changing slightly their output level.

Trade balances in our model set-up are endogenous based on the so-called global bank approach. As usual in comparative-static analysis, economy-wide primary factor stocks including capital are considered fixed. We retain the so-called regional household approach from the GTAP standard model, i.e., we don’t consider separate accounts for government and our representative household. The CDE demand function from GTAP standard model is expanded to a multi-layer nested demand system. Specifically, the parameters of the CDE demand function for individual products are aggregated to the product aggregates in the top-level demand function. These aggregates are disaggregated to CES nests (see De la Vega and Britz, 2026), to allow for differentiated cross-price effects.

We aggregate the Armington demand over all agents, neglecting the information on domestic and imported share by agent in the GTAP database. This information is mostly not available in the underlying raw data. Differences in domestic and imported shares result mainly from aggregation over the regions of the GTAP database. For our analysis, the impact of aggregation over agents should be quite limited, as we keep most of the regional detail in our analysis.

## 3.4 Impact and diversification metrics

From the CGE model, we define the changes compared to the benchmark value in two key impact metrics: real GDP and households' calorie intake. Real GDP is a quantitative index for the total final consumption by households, by government, and for investment in an economy. It captures the combined impact of changes in income and prices. Changes in average calorie consumption per capita reflect the combined impact of income changes and price changes on agri-food consumption based on the nested demand functions. To measure diversification at different scales – production, markets and diets -, we opted to use the metrics shown in Table 1. They are calculated at the benchmark and are thus unaffected by the shocks. These metrics can be defined from the benchmark data of the CGE model. Note that all metrics are defined at the level of the whole economy, while they might differ across regions and agents in a country or region. We cannot assess, for instance, how large differences in crop diversification are across farms, if import or export shares of products differ across regions, or if diet diversification varies across households. Moreover, the temporal aspect of crop diversification based on the sequence of crops grown on a plot cannot be quantified.

**Table 1: Diversification metrics**

| Food system level | Metric | Notes |
| --- | --- | --- |
| **Primary production** | Share of crop production | Measured in constant USD, for cereals and vegetables and fruits |
| **Markets** | Import share on domestic use | Measured in constant USD, for primary agriculture and processed food |
| | Export share on domestic production | Measured in constant USD, for primary agriculture and processed food |
| **Diets** | Household expenditure share | Measured in constant USD, for primary agriculture and processed food |

Notes: own elaboration.

## 3.5 Statistical analysis

We estimate linear regression models for the impact metrics using each shock (S=40) and model region (R=131) as an observation as follows:

$$Y_{r,s} = \boldsymbol{\alpha} + \boldsymbol{D}'_{r,0}\boldsymbol{\gamma} + \boldsymbol{W}'_{r,s}\boldsymbol{\theta} + \left(\boldsymbol{D}_{r,0} \otimes \boldsymbol{W}_{r,s}\right)'\boldsymbol{\mu} + \varepsilon_{r,s} \tag{1}$$

where $Y_{r,s} = \frac{y_{r,s}}{y_{r,0}} = (1 + g_{r,s})$ is the ratio of the post-shock simulated level $y_{r,s}$ to the benchmark value $y_{r,0}$, and $g_{r,s}$ is the percentage variation with respect to $y_{r,0}$; $D_{r,0}$ is a vector of diversification metrics at the production, markets, and diet scales at the benchmark (see Table 1); $W_{r,s}$ is a vector of yield shocks and import price shocks; and $\varepsilon_{r,s}$ is an error term. To study how diversification metrics condition the impact of the domestic and global shocks, and to avoid omitted interaction bias arising from the potential structural correlation among diversification scales (as shown below in Table 4), we include all pairwise interactions $\boldsymbol{D}_{r,0} \otimes \boldsymbol{W}_{r,s}$ simultaneously, where $\otimes$ is the Kronecker product. Standard errors are clustered at the region level to account for within-region error correlation across simulations. We use population as weights. Finally, $\alpha$, $\gamma$, $\theta$, and $\mu$ are parameters to be estimated.

Given that the data are generated by a CGE model, the data-generating process is deterministic, i.e., it is a mechanistic simulation model without randomness. Repeatedly running the same shock will always produce the same set of results. The error term $\varepsilon_{r,s}$ represents not-modeled structural heterogeneities (e.g., SAM structures and elasticities) and high-order non-linearities associated with the general equilibrium effects. It measures how well our regression describes the behavior of the highly non-linear CGE model with its several hundred thousand equations.

As discussed, we are interested in how diversification metrics condition the impact of the shocks. Let’s consider, for example, a specific domestic production shock $w_{r,s}$ and a particular diversification metric, $d_{r,0}$. Holding everything else constant (e.g., at means) from equation (1), the marginal effect of $w_{r,s}$ on $Y_{r,s}$ is as follows:

$$\frac{\partial Y_{r,s}}{\partial w_{r,s}} = \theta + \mu d_{r,0} = \tau(d_{r,0}) \tag{2}$$

Thus, how the shock propagates to the impact is a function of the impact metrics $d_{r,0}$. Note that $\theta$ measures the marginal effect of $w_{r,s}$ on the dependent variable when $d_{r,0}$ is equal to zero, something that does not make much sense in most cases. Suppose that $\tau(d_{r,0} = 0.5) = 0.15$, this means that a yield that is 1% higher than its 5-year moving average (i.e., going from 1 to 1.01) in a region with $d_{r,0} = 0.5$ increases, on average, $y_{r,s}$ with respect to $y_{r,0}$ by 0.15% (or equivalently, increases $Y_{r,s}$ by 0.15 percentage points).

To further understand the economic relevance of the marginal effects and make them comparable across the different shocks, we standardize them as follows:

$$\tilde{\tau}(d_{r,0}) = \tau(d_{r,0}) \frac{sd(w_{r,s})}{sd(Y_{r,s})} \tag{3}$$

where $sd()$ is the sample standard deviation. Therefore, $\tilde{\tau}(d_{r,0})$ measures how many standard deviations of the observed change in $Y_{r,s}$ is explained by an increase of one standard deviation of $w_{r,s}$, in a region with $d_{r,0}$ and holding everything else constant. Suppose $\tilde{\tau}(d_{r,0}) = -0.15$. This means that a positive shock of one standard deviation reduces $y_{r,s}$ relative to $y_{r,0}$ by 0.15 standard deviations of its observed dispersion in the sample.

# 4. Results

## 4.1 Shocks

Table 2 shows statistics for the yield shocks and the changes in import prices. They are summarized into groups of products and match the definition of the variables in the regression. The summary is necessary as the model distinguishes 34 individual crops, which typically each show different yield changes for any shock and model regions. The yield changes are the shocks to the model, while changes in import prices, also shown in Table 2, result from the interactions of the different model regions in the global economy as depicted by the CGE model. The import price changes can be understood as a summary of what matters in the Rest-of-the-World for any model region. Large changes in import prices indicate some larger changes in the model region’s trading partners. There are no world market prices in the model; instead, each region has its specific import price changes that reflect its bilateral trade relations and changes in its trading partners' production costs.

The table suggests that cereals show a higher standard deviation compared to other crops (oilseed, sugar crops, plant-based fibers, others) and to fruits and vegetables. The spread and standard deviation of the import prices are lower compared to the yield shocks. This reflects that, first, yield changes are not highly collinear across regions and, second, that there is no one-to-one impact of yield changes on price changes (see also Section 4.4.1).

**Table 2. Statistics of drivers: volatility of yield and import prices**

| | Changes in yields | | | Changes in import prices | |
| --- | --- | --- | --- | --- | --- |
| | Cereals | Fruits and vegs | Other crops | Primary Agriculture | Processed Food |
| mean | 0.999 | 1.003 | 1.001 | 1.014 | 1.014 |
| std | 0.100 | 0.060 | 0.074 | 0.051 | 0.051 |
| min | 0.266 | 0.612 | 0.355 | 0.844 | 0.844 |
| 25% | 0.967 | 0.981 | 0.977 | 0.982 | 0.982 |
| 50% | 1.000 | 1.000 | 1.000 | 1.007 | 1.007 |
| 75% | 1.035 | 1.022 | 1.026 | 1.038 | 1.038 |
| max | 1.932 | 1.567 | 2.000 | 1.547 | 1.547 |

Notes: own elaboration. All values are expressed as a relation to the benchmark, i.e., unity implies no change

In order to visualize the regional distribution of the volatility, we use maps in Appendix A. Note that in these maps, some countries share the shocks and show the same volatility. The maps hence do not always show the regional data detail available from FAOSTAT but rather the volatility driving our model results. Note further that the classification of the legends is not harmonized. Inspecting the maps reveals four points. First, as also seen from the table, the volatility differs across product groups. Second, volatility tends to be higher in arid and semi-arid regions. Third, regions far from the equator or at high altitudes can show high volatility. Fourth, geographically large countries such as China and India tend to show smaller volatility compared to smaller neighboring countries, especially if these large countries span different climate zones.

## 4.2 Diversification metrics

As seen from Table 3, the crop shares vary greatly across the model regions. On average, fruits and vegetables account for about 50% of production value, while cereals and other groups each account for roughly a quarter. Note here that we use countries as observations without weights. However, variation across countries is large; see also the maps in the appendix. The rest of the diversification metrics (i.e., markets and diet scales) are calculated both for primary agriculture products and processed food products. The share of imports on domestic use varies greatly. At the $75^{th}$ quantile, the share of imports on domestic sales for the two categories is below 45%, while the share of exports on production for the two categories is below 36%. Therefore, the global integration of the majority of the economies in the sample is rather low. Finally, at the $75^{th}$ quantile, the share of household expenditure is 6.4% and 2.1% for agricultural products and processed food, respectively, suggesting that for most countries these products do not account for a considerable part of the household’s budget.

**Table 3. Statistics on diversification metrics**

| | Shares on crop production value | | Import share on domestic use | | Export share on domestic production | | Household expenditure share | |
|---|---|---|---|---|---|---|---|---|
| | Cereals | Fruits and vegs | Agriculture | Processed Food | Agriculture | Processed Food | Agriculture | Processed Food |
| mean | 0.234 | 0.509 | 0.217 | 0.321 | 0.171 | 0.233 | 0.087 | 0.019 |
| std | 0.163 | 0.230 | 0.190 | 0.196 | 0.164 | 0.197 | 0.111 | 0.042 |
| min | 0.000 | 0.074 | 0.003 | 0.025 | 0.002 | 0.002 | 0.004 | 0.000 |
| 25% | 0.094 | 0.307 | 0.062 | 0.175 | 0.041 | 0.068 | 0.013 | 0.002 |
| 50% | 0.212 | 0.527 | 0.169 | 0.279 | 0.118 | 0.187 | 0.023 | 0.006 |
| 75% | 0.351 | 0.674 | 0.331 | 0.443 | 0.269 | 0.354 | 0.064 | 0.021 |
| max | 0.702 | 1.000 | 0.850 | 0.879 | 0.763 | 0.889 | 0.719 | 0.344 |

Notes: own elaboration. All values are expressed as relation to benchmark, i.e. unity implies no change

As expected, some of the covariates and diversification metrics are highly correlated (see Table 4). Fro instance, the share of crop production is negatively correlated across crops ($\rho = -0.64$). Whilst fruit and vegetables production is negatively correlated with the orientation towards primary agriculture exports ($\rho = -0.41$) and processed food exports ($\rho = -0.22$), and positively correlated with household expenditure on primary agriculture ($\rho = 0.25$), cereal production shows a moderate positive relationship with primary agriculture exports ($\rho = 0.25$) and a virtually zero relationship with import dependency ($\rho = 0.06$ and $\rho = -0.02$). This indicates that fruit and vegetable producers tend to focus more on the domestic market, whilst cereal producers are more integrated into export chains. The four market metrics are positively correlated with one another: export openness and import dependence move in tandem. This reflects intra-industry trade and integration into global agri-food value chains (processing of imported inputs for re-export or product differentiation). Household expenditure on primary agriculture falls significantly as dependence on primary imports ($\rho = -0.45$) and primary exports ($\rho = -0.34$) increases. Similarly, expenditure on processed foods falls as trade openness in processed goods increases ($\rho = -0.36$ for imports and $\rho = -0.39$ for exports). This reflects an effect of economic development (Engel’s Law): more open and commercially integrated economies have higher per capita incomes and, consequently, allocate a smaller proportion of the total household budget to food.

As discussed in Section 3.5, given that there are substantial correlations between dimensions, it is essential to include all interactions simultaneously ($\boldsymbol{D}_{r,0} \otimes \boldsymbol{W}_{r,s}$) in a single regression to avoid omitted variable bias. However, no partial correlation is greater than 0.64 in absolute terms, suggesting that each diversification metric contributes sufficient independent variation to identify primary production, markets, and dietary diversification scales separately without perfect multicollinearity.

**Table 4. Partial Correlation between Diversification metrics**

| | Crop production share: cereals | Crop production share: vegetables and fruits | Import share in domestic use: primary agriculture | Import share in domestic use: processed food | Export share on production: primary agriculture | Export share on production: processed food | Household expenditure share: primary agriculture | Household expenditure share: processed food |
|---|---|---|---|---|---|---|---|---|
| Crop production share: cereals | 1.00 | | | | | | | |
| Crop production share: vegetables and fruits | -0.64 | 1.00 | | | | | | |
| Import share in domestic use: primary agriculture | 0.06 | -0.02 | 1.00 | | | | | |
| Import share in domestic use: processed food | -0.02 | 0.11 | 0.58 | 1.00 | | | | |
| Export share on production: primary agriculture | 0.25 | -0.41 | 0.43 | 0.23 | 1.00 | | | |
| Export share on production: processed food | 0.11 | -0.22 | 0.40 | 0.62 | 0.52 | 1.00 | | |
| Household expenditure share: primary agriculture | -0.12 | 0.25 | -0.45 | 0.03 | -0.34 | -0.04 | 1.00 | |
| Household expenditure share: processed food | 0.08 | -0.22 | -0.31 | -0.36 | 0.02 | -0.39 | -0.03 | 1.00 |

Notes: own elaboration.

## 4.3 Impact metrics

As seen from Table 5, the standard deviation of the relative changes of the impact metrics is not much larger than 1%. For 75% of the model regions, one could conclude that yield variability is not macro-critical: neither real GDP nor average calorie intake per capita show huge sensitivity. The maps in Appendix A show the geographical distribution. There are some outliers to observe, as seen from the max columns. As expected, calorie intake is more closely related to crop production and shows a higher volatility than real GDP.

**Table 5. Statistics impact metrics**

| | Calories | Real GDP |
|---|---|---|
| mean | 1.000 | 0.999 |
| std | 0.031 | 0.013 |
| min | 0.513 | 0.652 |
| 25% | 0.994 | 0.999 |
| 50% | 0.999 | 1.000 |
| 75% | 1.004 | 1.001 |
| max | 1.845 | 1.122 |

Notes: own elaboration. All values are expressed as a relation to the benchmark, i.e. unity implies no change

## 4.4 Statistical analysis

### 4.4.1 Understanding the model reactions: the effect on producer prices

The first-order effect of a positive yield shock on the model is that a higher output is achieved at the same input use. This translates into cost savings and thus price decreases, as seen from Figure 3 for cereals, both for the same product group but also for crops in total. The effect differs across product groups, for instance, reflecting how flexible demand reacts to the higher output. Variables shown in the figures below are relative changes from the benchmark.[5] A no change for a driver, i.e. a value of unity on the horizontal axis, will be accompanied by no change in the price. The first three plots show the direct impact of yield changes. If yields drop on average for any of the three crop groups, i.e., a shock below unity, cereal prices increase; if yields increase, prices fall. Falling prices for livestock or for processed food also imply falling cereal prices. The last three graphs show the impact of shocks from global markets by changes in import prices. If the average price of all crops increases, it has an almost 1:1 impact on the prices of cereals. Changes in import prices for livestock and for processed food show a smaller spread but a higher impact on cereal prices. Similar relations can be found for fruits and vegetables (Figure 4) and for other crops (Figure 5) but they are less clear, especially for import prices. For fruits and vegetables, this reflects that they are in many regions mostly produced domestically with limited import shares.

**Figure 3. Conditional Scatter plots between shocks and changes in cereals output prices**

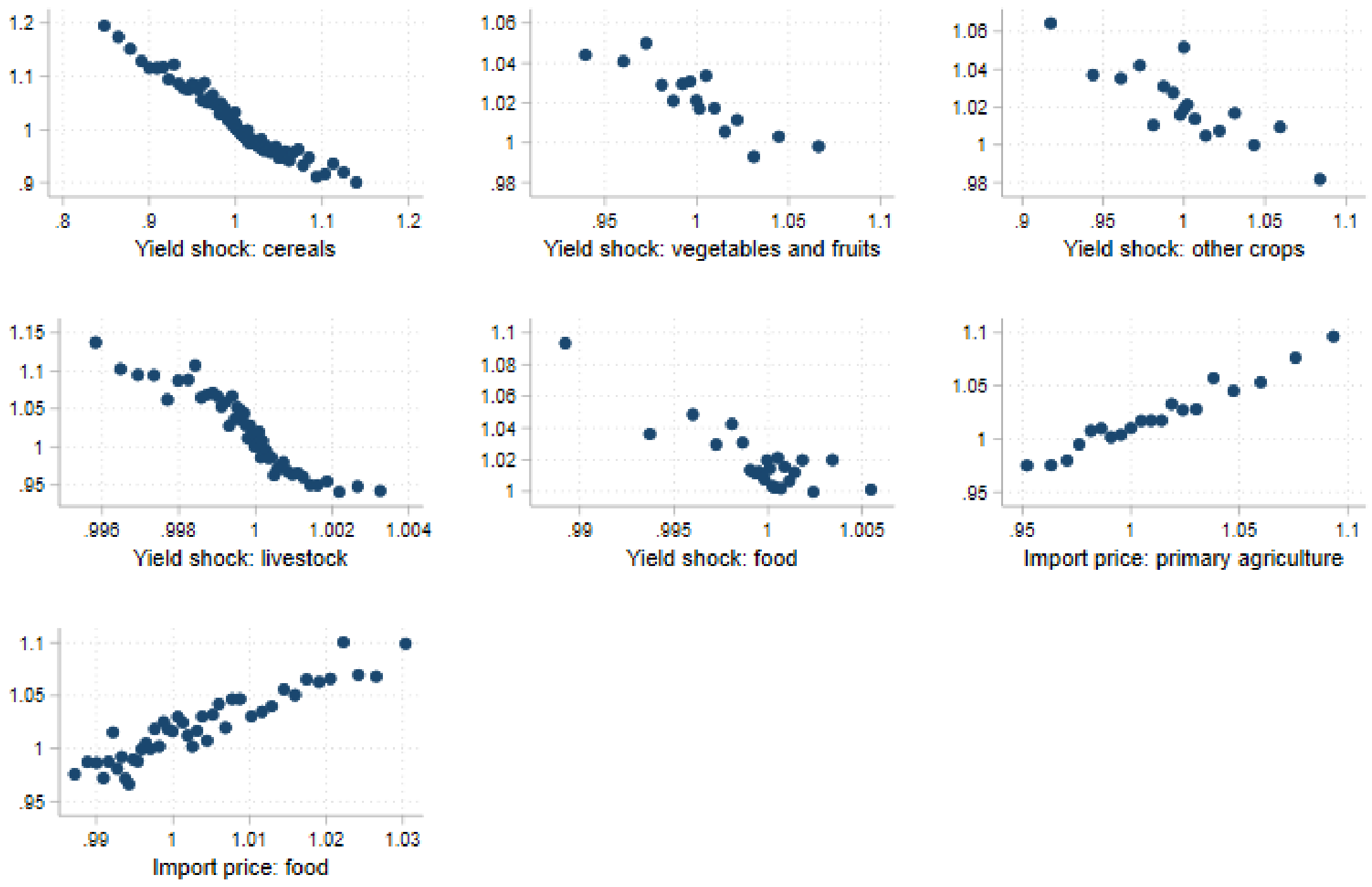

Notes: Own elaboration. Cases falling outside the 5–95 per cent range of the variable distributions are excluded.

[5] The unconditional scatterplots group the x-axis variable into equal-sized bins, compute the mean of the x-axis and y-axis variables inside each bin, and plot those bin means to show the conditional relationship. If controls are included, both the x-axis and y-axis variables are residualized before computing bin means. Residualization involves performing a regression of the x-axis and y-axis variables against the control variables, taking the residuals, and adding back each variable's sample mean so the axes stay on familiar units before binning and plotting.

**Figure 4. Conditional Scatter plots between shocks and changes in vegetables and fruits output prices**

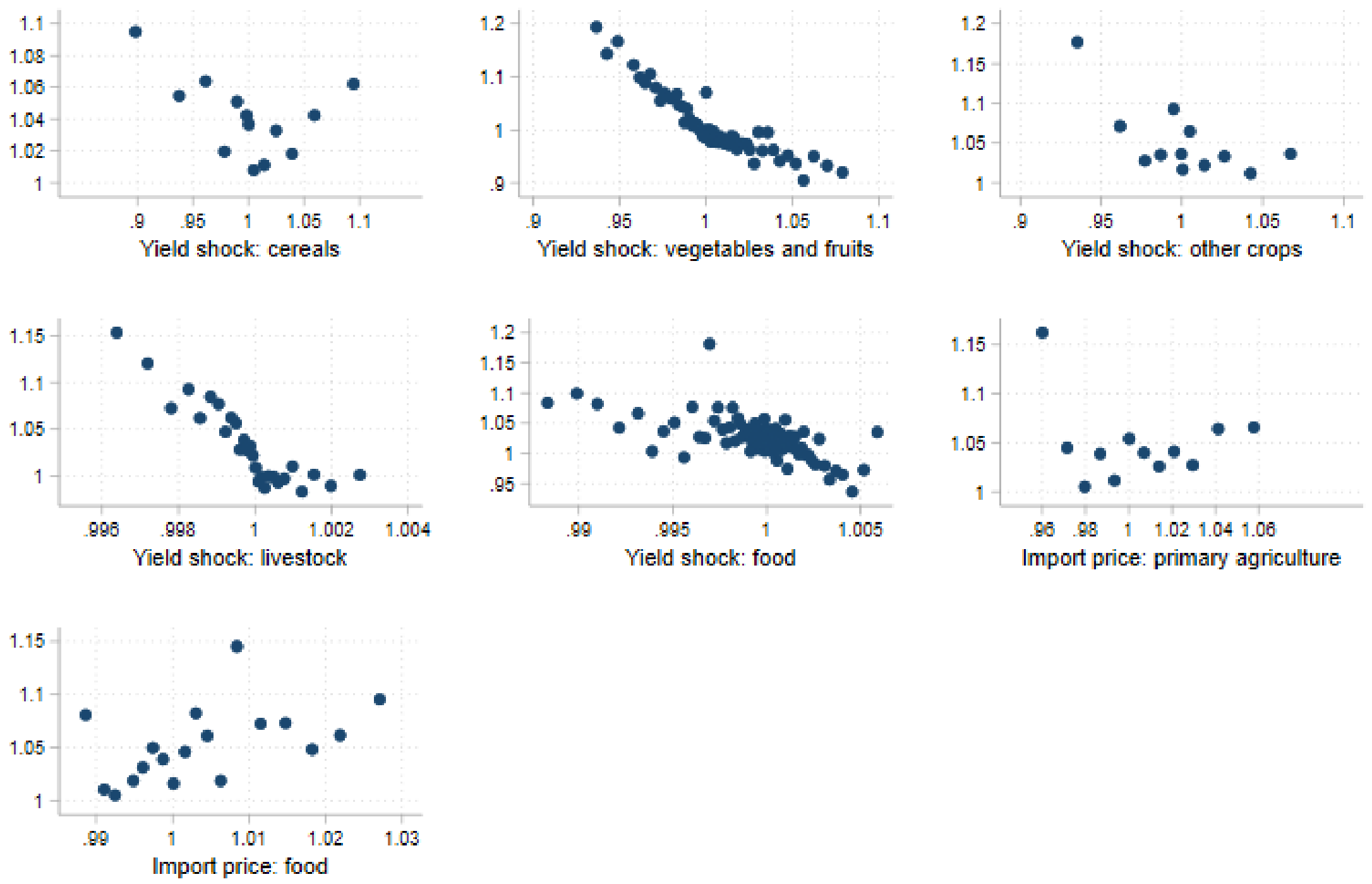

Notes: Own elaboration. Cases falling outside the 5–95 per cent range of the variable distributions are excluded.

**Figure 5. Conditional Scatter plots between shocks and changes in other crops output prices**

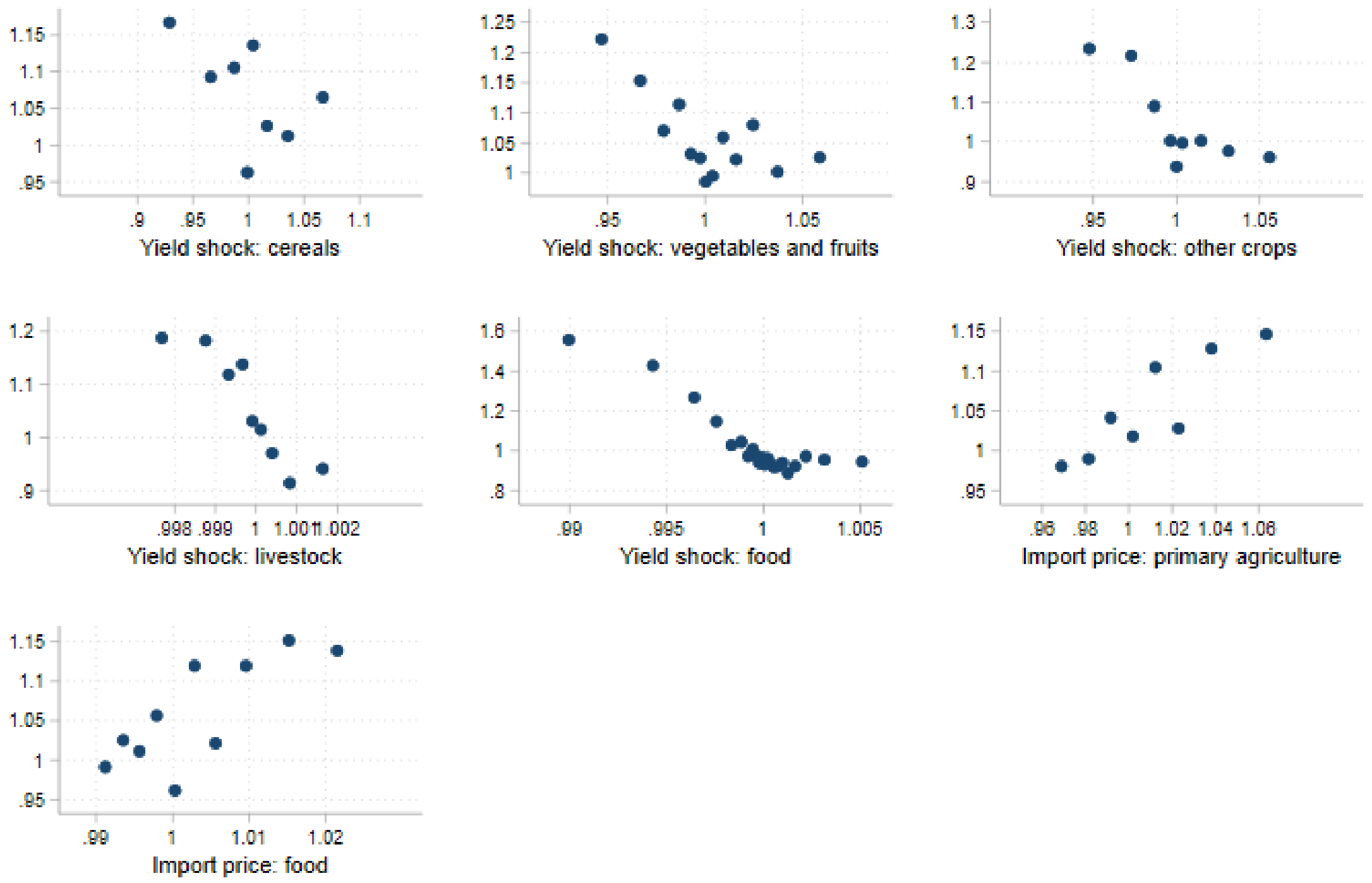

Notes: Own elaboration. Cases falling outside the 5–95 per cent range of the variable distributions are excluded.

### 4.4.2 Econometric estimates

The results of estimating equation (1) are shown in Table B2. Each table includes three columns for each dependent variable. The first column includes only the shocks; the second includes the shocks and the diversification metrics; and the third also includes the interaction terms between them (see equation 1 in section 3.5).

As discussed, the estimation errors of the econometric model represent not-modeled structural heterogeneities and high-order non-linearities associated with the general equilibrium effects. While machine-learning-based approaches can perfectly replicate these relations (cf. Britz and Storm 2026), their non-parametric nature makes it hard or even impossible to derive standard errors of marginal impacts. Against the background of the CGE’s model non-linearity and the dependence of its results on the parameters in each equation that differ across model regions, the fit of the linear regression is astonishingly high.

As can be seen in the first two columns of each dependent variable (Table A2), we find that the yield shocks (xs_ variables) have statistically significant and positive effects on both indicators, except for cereal shocks that have no statistically significant effect on real GDP and negatively impact calorie intake. Regarding the diversification metrics, they are all not statistically significant in the models without interactions terms (columns 2 and 5), except for the share of primary agriculture in household total expenditure, which is negatively associated with real GDP.

To answer our research question, i.e., how does food system diversification influence the impacts of crop yield shocks, we derive marginal effects of yield shocks at different values of the diversification metrics, holding all other factors constant (see equations 2 and 3 in Section 3.5). The results are shown in Figures 6-15, including four panels for diversification scales (primary production, marketing, sourcing, and diets), and thus showing how the diversification metrics condition the impact of crop yield and import price shocks. The results are also presented in Tables B3 and B4 in Appendix B. The marginal effects are calculated at the $5^{th}$, $25^{th}$, $50^{th}$, $75^{th}$, and $95^{th}$ percentiles of the distributions of the diversification metrics, indicated in the figures as triangles. Over each point estimate, we show stars denoting statistical significance (*** $p<0.01$, ** $p<0.05$, * $p<0.1$). The marginal effects are reported standardized as depicted in equation 3 in Section 3.5. For example, they should be read as follows: *assessing at the 95th percentile of the share of cereals on crop production, a one-standard-deviation increase in the cereal shock is associated with a change of 0.2 standard deviations in the ratio of real GDP to the benchmark* (see Figure 6). However, for the sake of brevity, in the rest of this section we just mention the sign of the slope (i.e., whether a diversification metric increases or decreases the impact of the shocks) and the range of values and statistical significance of the marginal effects.

**Figure 6. Cereal Shocks on Real GDP**

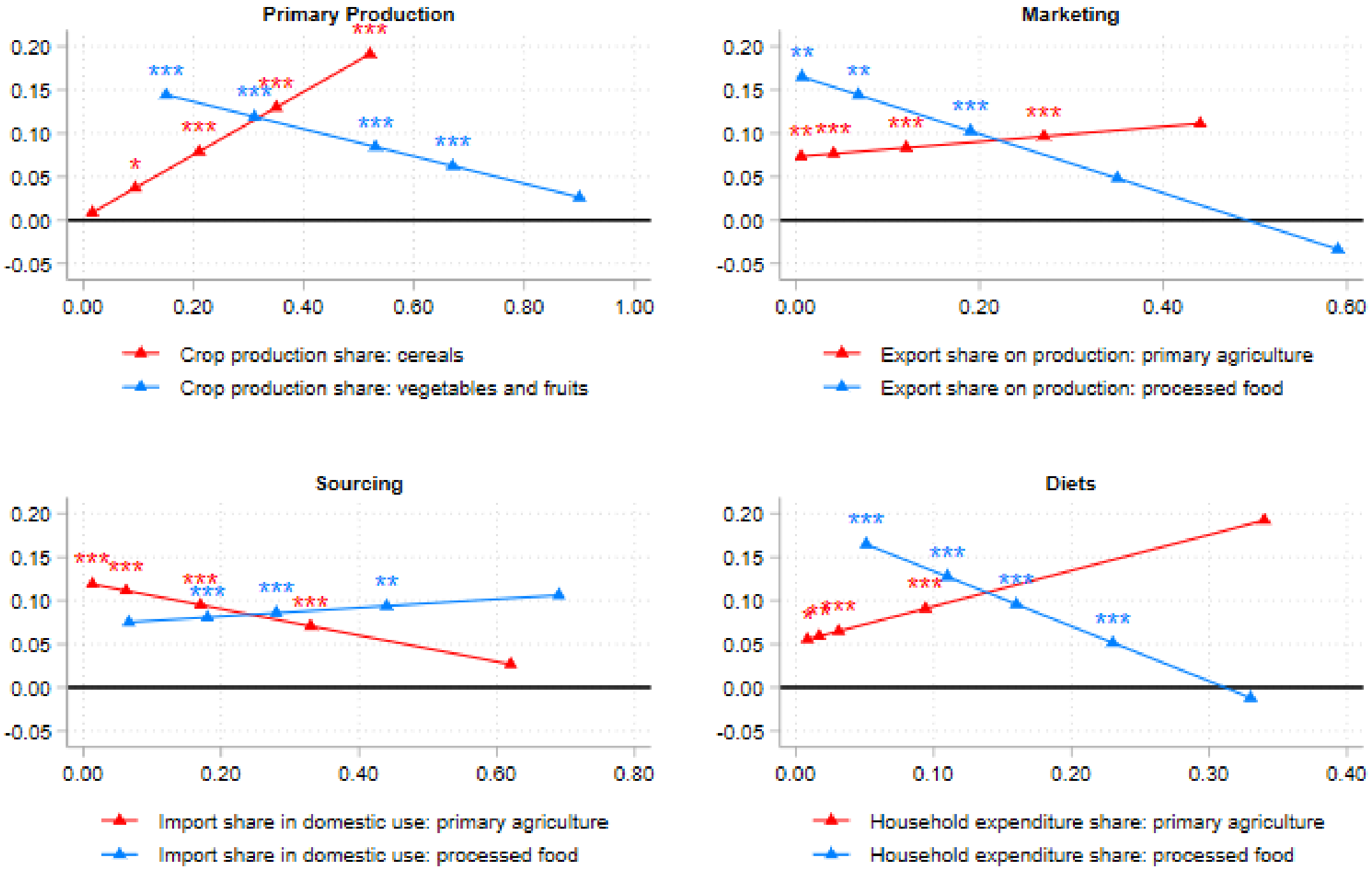

Notes: Own elaboration.

*The impact of cereal shocks on Real GDP* **(**Figure 6**):** Cereal shocks are, in most cases, *positively associated with real GDP*, and this impact is conditioned by the diversification metrics:

- *Primary Production Scale:* as expected, higher shares of cereals increase the impact of cereal yield shocks on real GDP (ranging from 0.09 to 0.19), while higher shares of fruits and vegetables decrease it (ranging from 0.14 to 0.026). The marginal effects are statistically significant, except for the $95^{th}$ percentile of the vegetables and fruits share and the $5^{th}$ percentile of the cereals share. Meanwhile, the marginal effect evaluated at the 5th percentile of the share of cereals on crop production is zero and not statistically significant.
- *Marketing scale:* the impact of the cereal shocks is slightly increasing in the share of primary agriculture exports on production (going from 0.07 to 0.11) and decreasing in the share of processed food exports on production (ranging from 0.17 to -0.03). The marginal effects are statistically significant, except for the 75th and 95th percentiles of the food share and the $95^{th}$ percentile of the primary agriculture share.
- *Sourcing scale:* In this case, the opposite occurs: the impact of the cereal shocks is decreasing in the share of primary agriculture exports on production (ranging from 0.12 to 0.03) and slightly increasing in the share of processed food exports on production (going from 0.08 to 0.11).
- *Diets scale:* the impact of the cereal shocks is increasing in the share of primary agriculture on household expenditure (going from 0.06 to 0.20) and decreasing in the share of processed food exports on production (ranging from 0.17 to -0.01). The marginal effects are statistically significant, except for the 95th percentiles.

*The impact of cereal shocks on Calorie Intake* **(**Figure 7**):** Cereal shocks are in most cases *negatively associated with calorie intake*, and this impact is, in some cases, conditioned by the diversification metrics:

- *Primary Production Scale:* the impact of the cereal shocks is virtually flat at the primary production scale. Marginal effects range from -0.14 to -0.165, and they are all statistically significant, except for the $95^{th}$ percentile of the share of vegetables and fruit on crop production.
- *Marketing scale:* the impact of the cereal shocks is increasing in absolute terms in the share of primary agriculture exports on production (going from -0.03 to -0.34) and decreasing in absolute terms in the share of processed food exports on production (ranging from -0.27 to 0.04). For the primary agriculture share, the effects are statistically significant for the $50^{th}$, $75^{th}$ and $95^{th}$ percentiles, whilst for the processed food share for the $5^{th}$, $25^{th}$ and $50^{th}$ percentiles.
- *Sourcing scale:* In this case, the opposite occurs: the impact of the cereal shocks is decreasing in absolute terms in the share of primary agriculture exports on production (going from -0.19 to -0.072) and increasing in absolute terms in the share of processed food exports on production (ranging from 0.021 to -0.4). For the primary agriculture share, the effects are all statistically significant, except for the $95^{th}$ percentiles, whilst for the processed food share, they are not statistically significant for the $5^{th}$ and $25^{th}$ percentiles.
- *Diets scale:* the impact of the cereal shocks is slightly increasing in absolute terms in the share of processed food on household expenditure (going from -0.14 to -0.16). At the 5th, 25th, and 50th percentiles of the share of processed food exports on production, the marginal effects are positive and decreasing (0.18 to 0.08). At the 75th and 95th percentiles, the marginal effects become increasingly negative, reaching -1.2 at the $95^{th}$ percentile. The marginal effects are all statistically significant.

**Figure 7. Cereal Shocks on Calorie Intake**

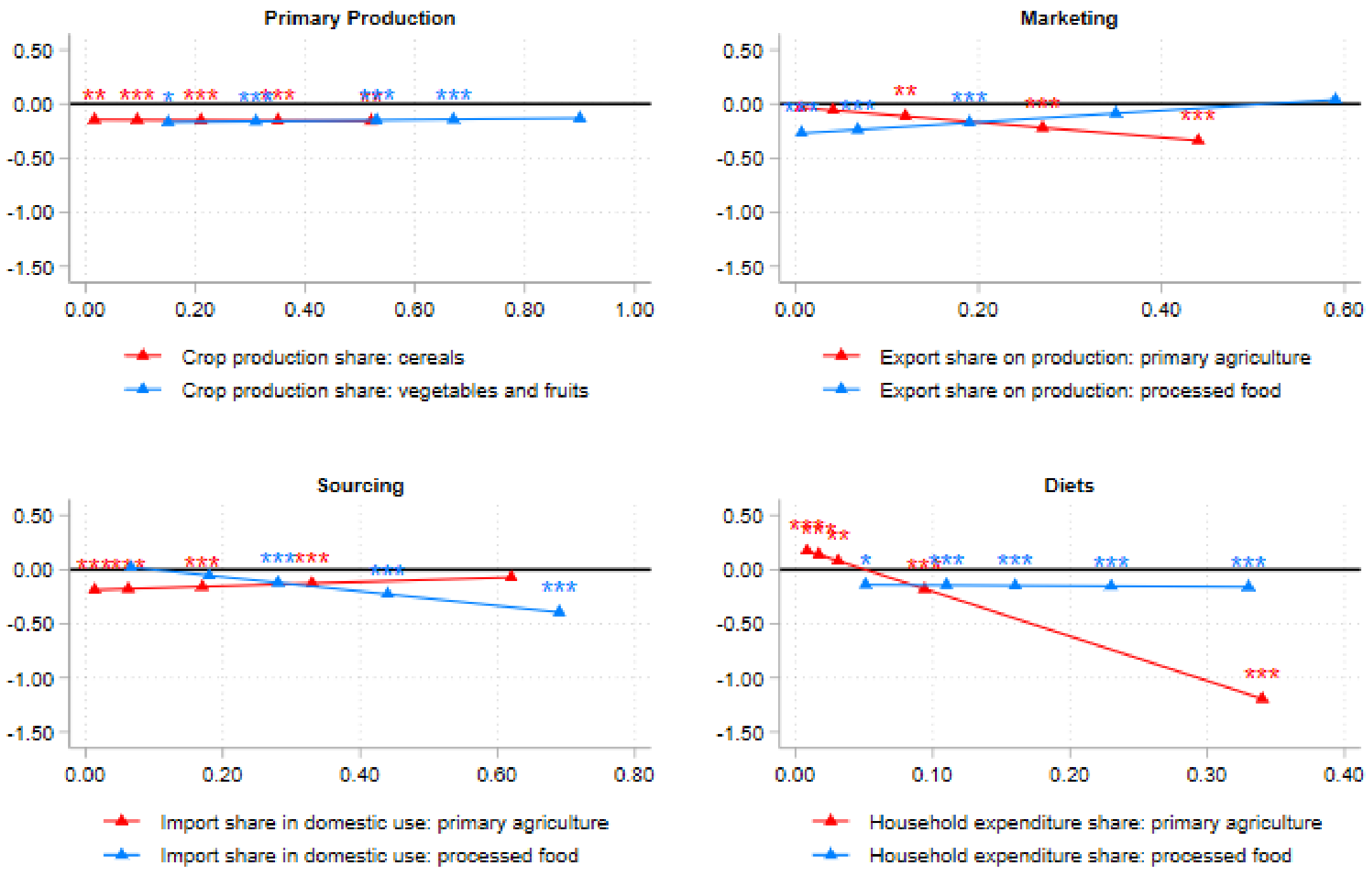

Notes: Own elaboration.

*The impact of vegetable and fruit shocks on Real GDP* **(**Figure 8**):** vegetable and fruit shocks are *positively associated with real GDP*, and this impact is, in some cases, conditioned by the diversification metrics:

- *Primary Production Scale:* as expected, the impact of the vegetable and fruit shocks is virtually flat for the share of cereals in crop production (ranging between 0.17 and 0.18), but increasing in the share of vegetables and fruit (ranging from 0.07 to 0.29). All marginal effects are statistically significant.

- *Marketing scale:* The impact of the vegetable and fruit shocks is increasing in both dimensions of the marketing scale. The effects are all statistically significant, ranging from 0.14 to 0.23.
- *Sourcing scale:* the impact of the vegetable and fruit shocks is decreasing in both dimensions of the sourcing scale. The effects are all statistically significant, ranging from 0.2 to 0.13.
- *Diets scale:* the impact of the vegetable and fruit shocks is slightly increasing in the share of processed food on household expenditure (going from 0.14 to 0.22), and is statistically significant. For the share of primary agriculture, it is close to zero at the $5^{th}$ and $25^{th}$ percentiles, but statistically significant and increasing at the $50^{th}$, $75^{th}$, and $95^{th}$ percentiles, ranging from 0.06 to 0.70.

**Figure 8. Vegetables and Fruits Shocks on Real GDP**

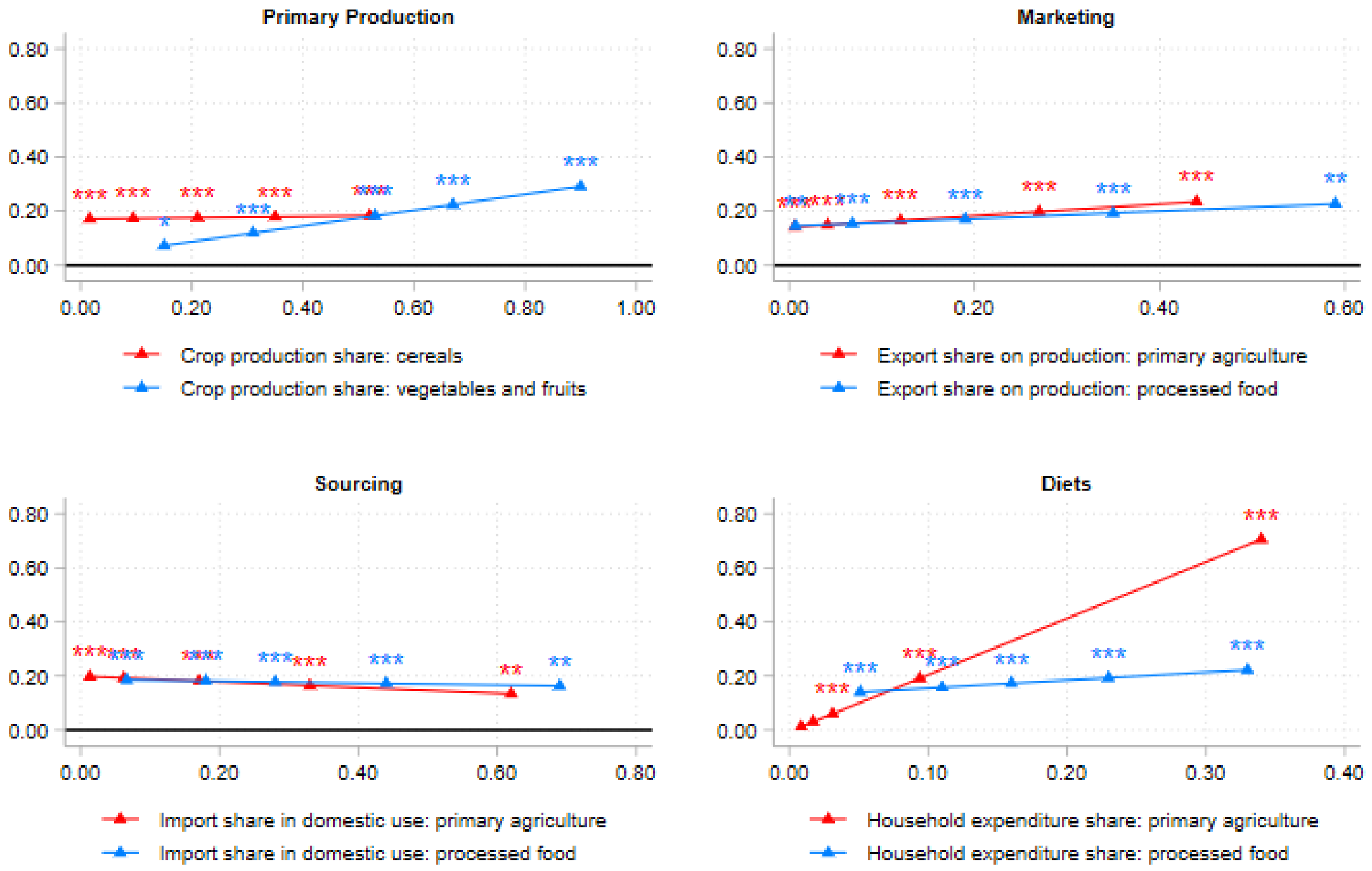

Notes: Own elaboration.

*The impact of vegetable and fruit shocks on Calorie Intake* **(**Figure 9**):** vegetable and fruit shocks are *positively associated with Calorie Intake*, and this impact is, in some cases, conditioned by the diversification metrics:

- *Primary Production Scale:* as expected, the impact of the vegetable and fruit shocks is virtually flat for the share of cereals in crop production (ranging between 0.16 and 0.18), but increasing in the share of vegetables and fruit (ranging from 0.07 to 0.27). All marginal effects are statistically significant, except for the $5^{th}$ percentile of the vegetable and fruit share.
- *Marketing scale:* The impact of the vegetable and fruit shocks is increasing the share of primary agriculture exports in production (ranging from 0.11 to 0.26), while decreasing in the share of processed food (ranging from 0.2 to 0.12). The effects are all statistically significant, except for the $95^{th}$ percentile of the food share.
- *Sourcing scale:* The impact of the vegetable and fruit shocks is decreasing the share of primary agriculture imports in domestic use (ranging from 0.20 to 0.1), while increasing in the share of processed food (ranging from 0.11 to 0.25). The effects are all statistically significant.
- *Diets scale:* the impact of the vegetable and fruit shocks is slightly decreasing in the share of processed food on household expenditure (going from 0.18 to 0.14), and is statistically significant.

For the share of primary agriculture, it is close to zero at the $5^{th}$ and $25^{th}$ percentiles, but statistically significant and increasing at the $50^{th}$, $75^{th}$, and $95^{th}$ percentiles, ranging from 0.04 to 0.72.

**Figure 9. Vegetables and Fruits Shocks on Calorie Intake**

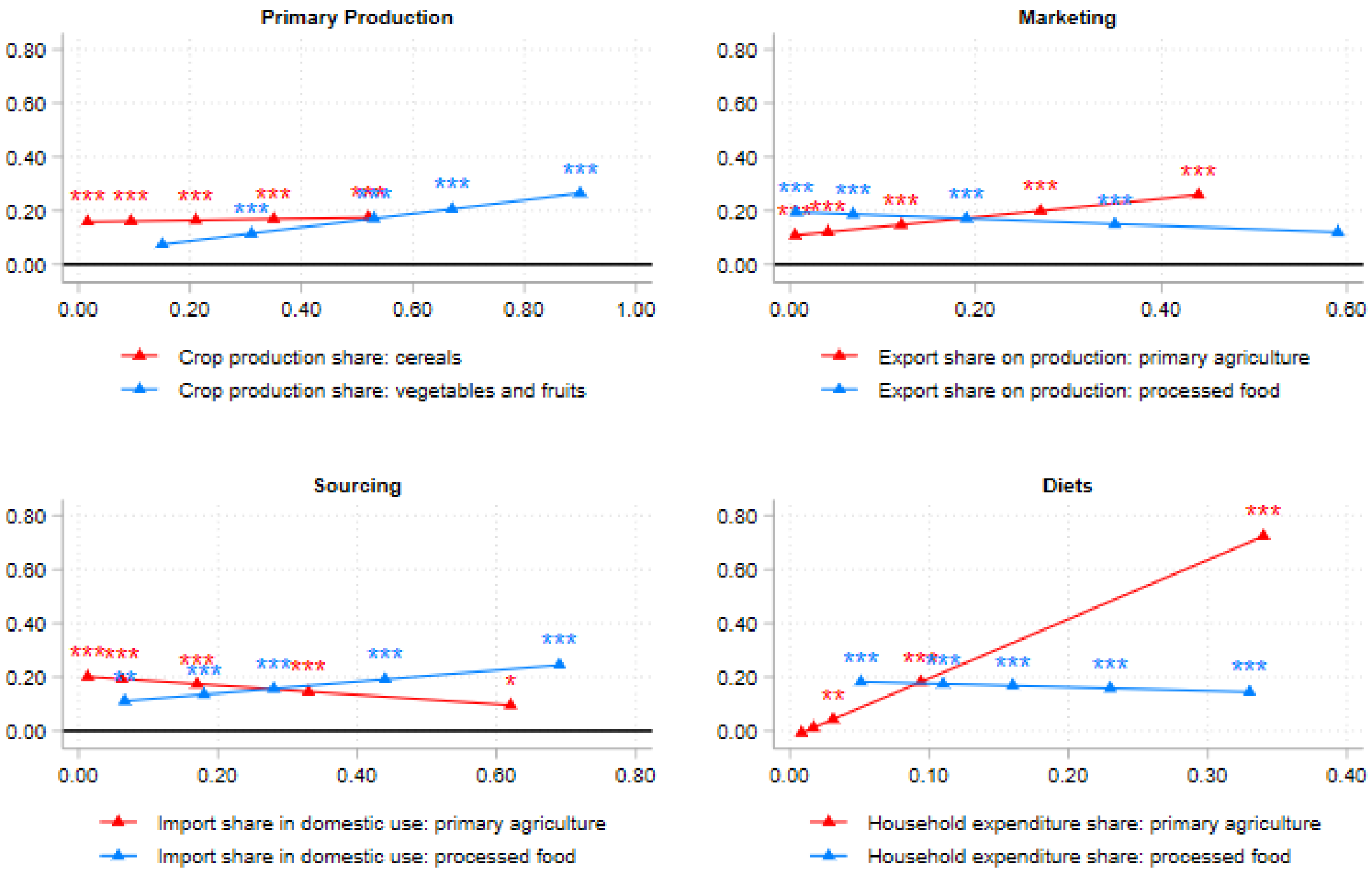

Notes: Own elaboration.

*The impact of other crops shocks on Real GDP* **(**Figure 10**):** other crops shocks are, in most cases, *positively associated with real GDP*, and this impact is, in some cases, conditioned by the diversification metrics:

- Primary Production Scale: as expected, the impact of the other crops shocks is decreasing in the share of cereals and vegetables and fruits on production. For the share of cereals, the marginal effects range between 0.29 and -0.08, whilst for the vegetables and fruit share, between 0.4 and -0.16. All marginal effects are statistically significant.
- *Marketing scale:* The impact of the other crops shocks is decreasing in the share of primary agriculture exports on production, ranging between 0.17 and 0.07, while flat at the share of processed food at a value of 0.13. The effects are all statistically significant.
- *Sourcing scale:* the impact of the other crops shocks is somewhat increasing in the share of primary agriculture imports on domestic use, ranging between 0.12 to 0.16, whilst slightly decreasing in the food share, ranging from 0.16 to 0.10. The effects are all statistically significant.
- *Diets scale:* the impact of the other crops shocks is increasing in both dimensions of the diets scale. For the share of primary agriculture, the effects range between 0.09 and 0.26, whilst for the food share between 0.08 and 0.2. The effects are all statistically significant.

**Figure 10. Other Crops Shocks on Real GDP**

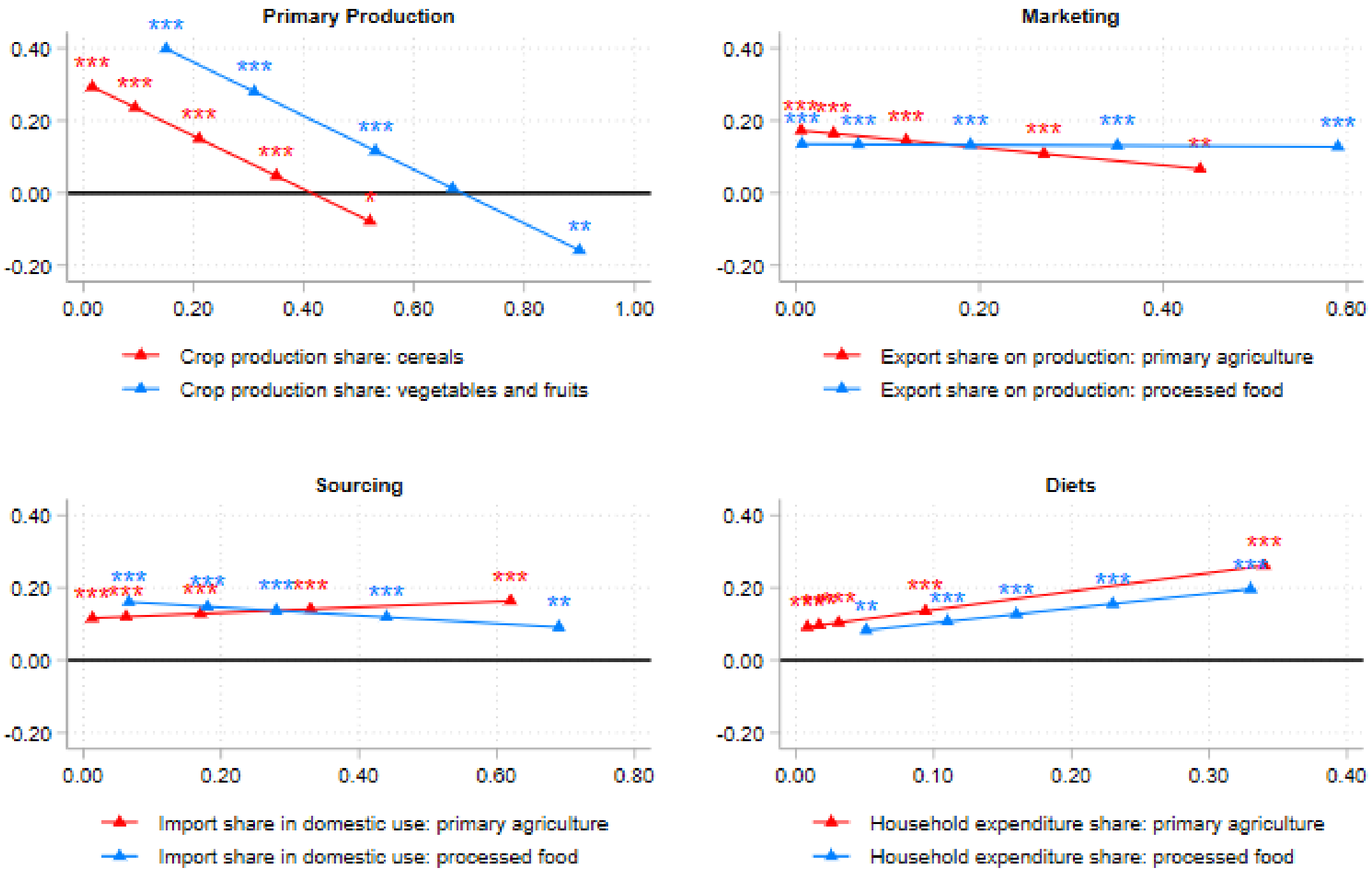

Notes: Own elaboration.

*The impact of other crops shocks on Calorie Intake* **(**Figure 11Figure 7**):** other crops shocks are, in most cases, *positively associated with Calorie Intake*, and this impact is, in some cases, conditioned by the diversification metrics:

- *Primary Production Scale:* as expected, the impact of the other crops shocks is decreasing in the share of cereals and vegetables and fruits on production. For the share of cereals, the marginal effects range between 0.09 and -0.02, whilst for the vegetables and fruit share, between 0.17 and -0.09. All marginal effects are statistically significant, except for the $75^{th}$ and $95^{th}$ percentiles of the cereal share and the $75^{th}$ of the vegetable and fruit share.
- *Marketing scale:* The impact of the other crops shocks is slightly decreasing in both dimensions of the marketing scale, with effects ranging between 0.06 and 0.02. All marginal effects are statistically significant, except for the $75^{th}$ and $95^{th}$ percentiles of the primary agriculture share and the $95^{th}$ of the food share.
- *Sourcing scale:* the impact of the other crops shocks is flat at the primary agriculture share, with an effect of 0.04, only significant at the $50^{th}$ and $75^{th}$ percentiles. It is slightly increasing in the share of processed food, but also only significant at the $50^{th}$ and $75^{th}$ percentiles, with values of 0.04 and 0.06, respectively.
- *Diets scale:* the impact of the other crops shocks is virtually flat in both dimensions of the diets scale. For the share of primary agriculture, the effects range between 0.04 and 0.06 and are all statistically significant except for the $95^{th}$ percentile, whilst for the food share between 0.03 and 0.07, and only statistically significant for the $50^{th}$ and 75 percentiles.

**Figure 11. Other Crops Shocks on Calorie Intake**

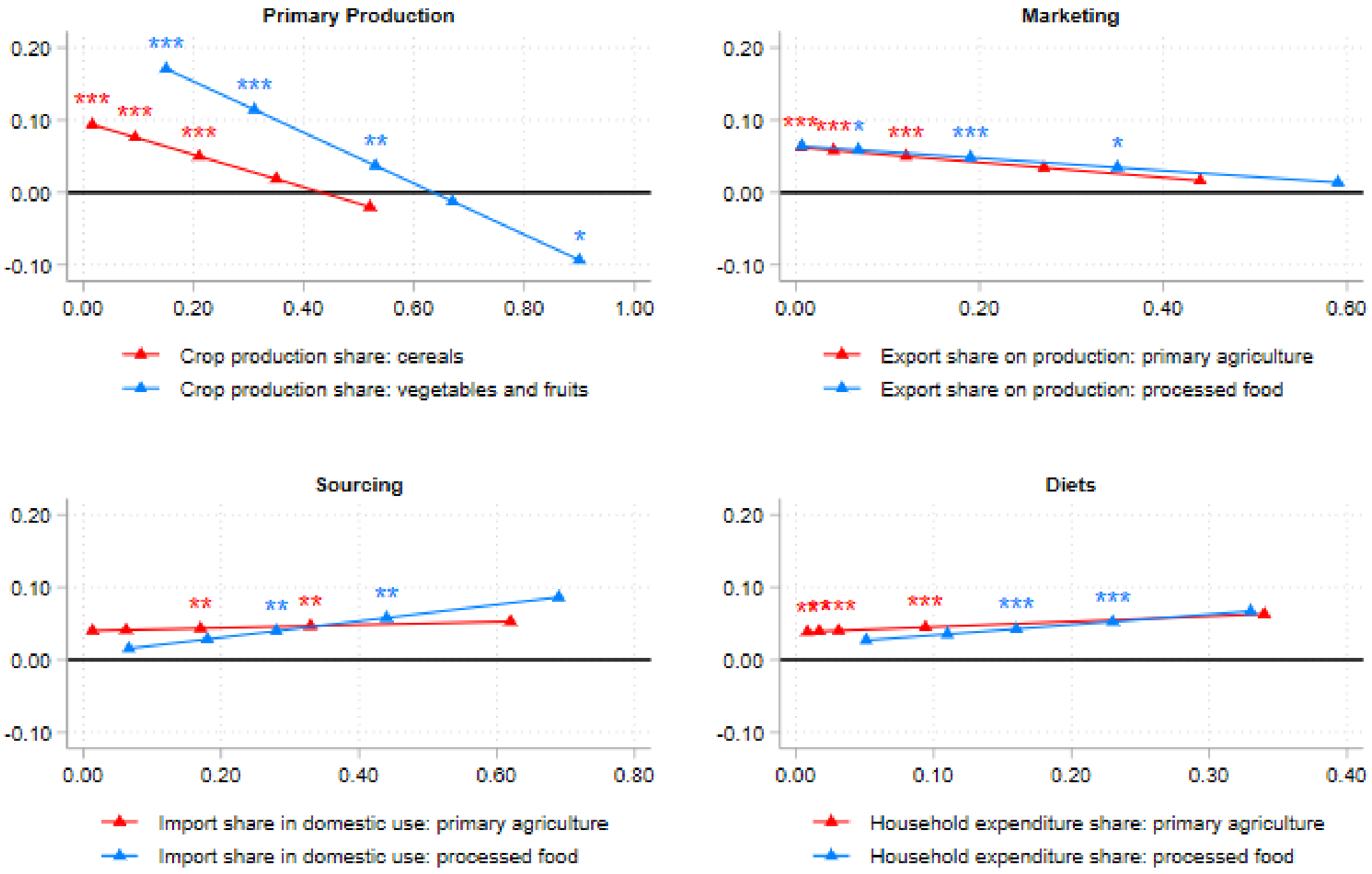

Notes: Own elaboration.

*The impact of primary agricultural import price shocks on Real GDP* **(**Figure 12**):** primary agricultural import price shocks are, in most cases, *negatively associated with real GDP*, and these impacts are conditioned by the diversification metrics:

- *Primary Production Scale:* the marginal effects curve is flat and not statistically significant in the share of vegetables and fruits, whilst decreasing in the share of cereals. They are statistically significant only at the $75^{th}$ and $95^{th}$ percentiles of the cereals share, with values of -0.03 and -0.06 respectively.
- *Marketing scale:* the impact of these shocks is virtually zero at the marketing scale, and none of the effects are statistically significant.
- *Sourcing scale:* the impact of the primary agricultural import price shocks is decreasing in the share of primary agriculture exports on production (ranging from 0.01 to -0.07), but not statistically significant. It is increasing in the food share but only statistically significant at the $5^{th}$, $25^{th}$, and $50^{th}$ percentiles, with values ranging between -0.07 and -0.03.
- *Diets scale:* the impact of these shocks is decreasing in the share of primary agriculture on household expenditure (going from 0 to -0.12), but only statistically significant at the $95^{th}$ percentile. Meanwhile, it is increasing in the food share, ranging from -0.07 to 0.05, and is statistically significant, except for the $50^{th}$ and 75th percentiles.

**Figure 12. Primary Agricultural Import Price Shocks on Real GDP**

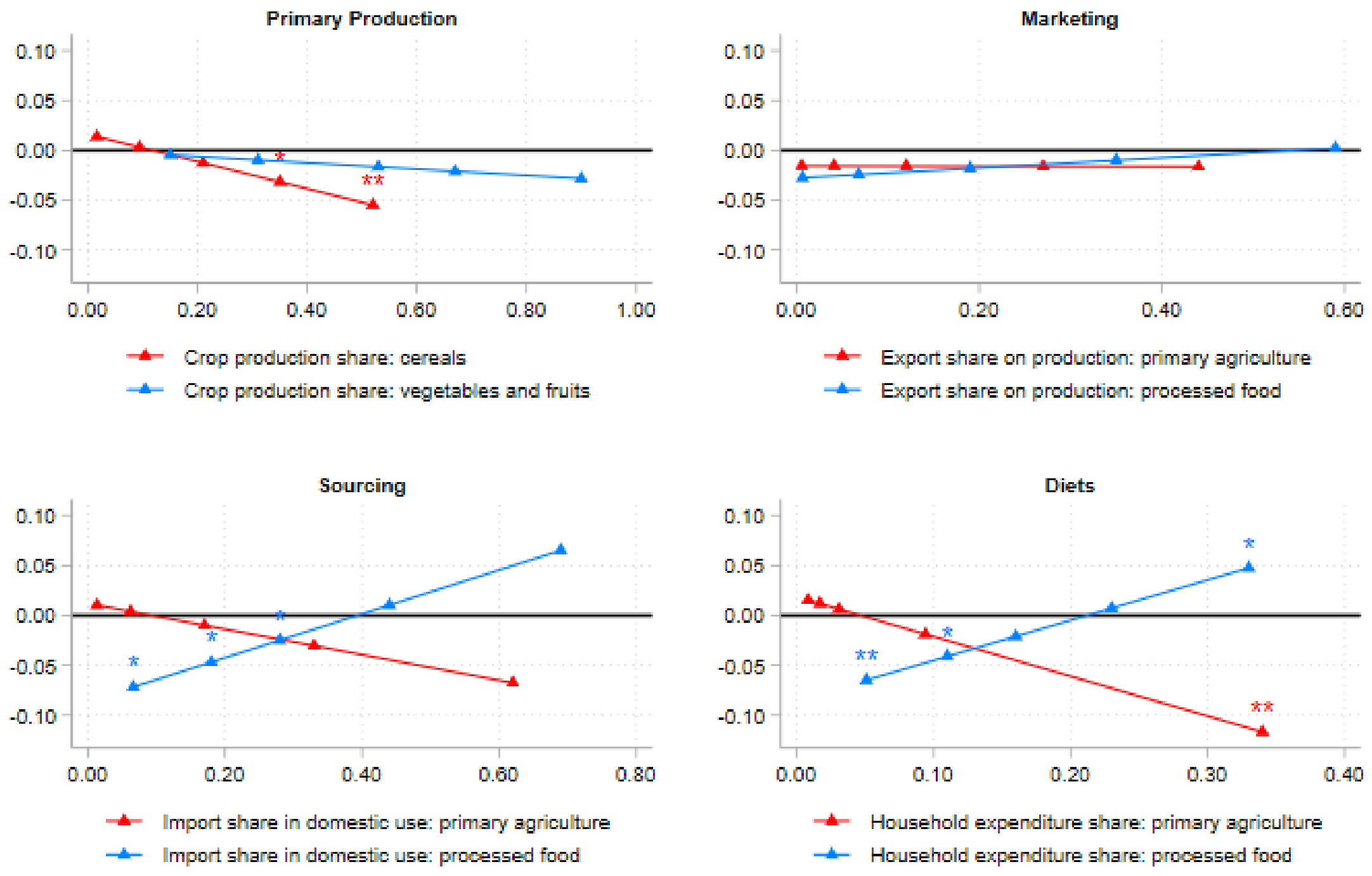

Notes: Own elaboration.

*The impact of primary agricultural import price shocks on Calorie Intake* **(**Figure 13**):** primary agricultural import price shocks have mixed effects on Calorie Intake, and these impacts are conditioned by the diversification metrics:

- *Primary Production Scale:* the marginal effects curve is slightly increasing at the primary production scale, but only statistically significant at the $5^{th}$ and $25^{th}$ percentiles of the cereals share, with values of -0.05 and -0.04, respectively.
- *Marketing scale:* the impact of these shocks is increasing in the primary agriculture share, being negative and statistically significant at the $5^{th}$, $25^{th,}$ and $50^{th}$ percentiles (with values ranging between -0.11 and -0.05), and positive and statistically significant at the $95^{th}$ percentile, with an effect of 0.11.
- *Sourcing scale:* the impact of these shocks is decreasing in the primary agriculture share, being positive and statistically significant at the $5^{th}$ and $25^{th}$ percentiles, with values of 0.13 and 0.09, respectively, and negative and statistically significant at the $75^{th}$ and $95^{th}$ percentiles, with values of -0.11 and -0.34, respectively. On the contrary, the marginal effects are negative and statistically significant at the $5^{th}$ , $25^{th}$, and $50^{th}$ percentiles of the food share, with values ranging between -0.21 and -0.06, whilst being positive and statistically significant at the $75^{th}$ and $95^{th}$ percentiles, with values of 0.06 and 0.25, respectively.
- *Diets scale:* the impact of these shocks is decreasing in the share of primary agriculture on household expenditure (going from 0 to -0.21), but only statistically significant at the $95^{th}$ percentile. Meanwhile, it is increasing in the food share, ranging from -0.08 to 0.04, but only significant at the $5^{th}$ and $25^{th}$ percentiles.

**Figure 13. Primary Agricultural Import Shocks on Calorie Intake**

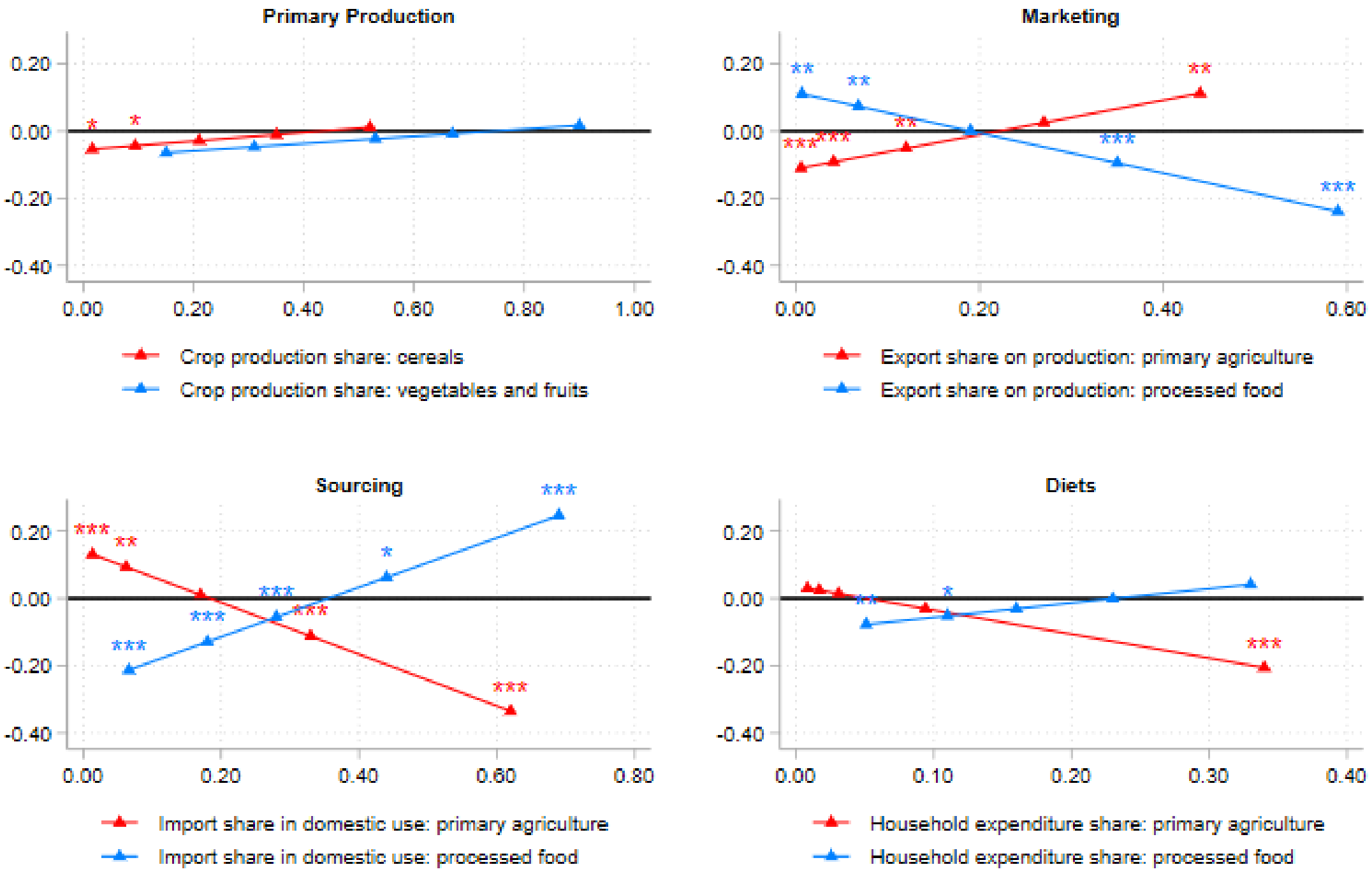

Notes: Own elaboration.

*The impact of food import price shocks on Real GDP* **(**Figure 14**):** food import price shocks have minor and not statistically significant effects on Real GDP.

**Figure 14. Food Import Price Shocks on Real GDP**

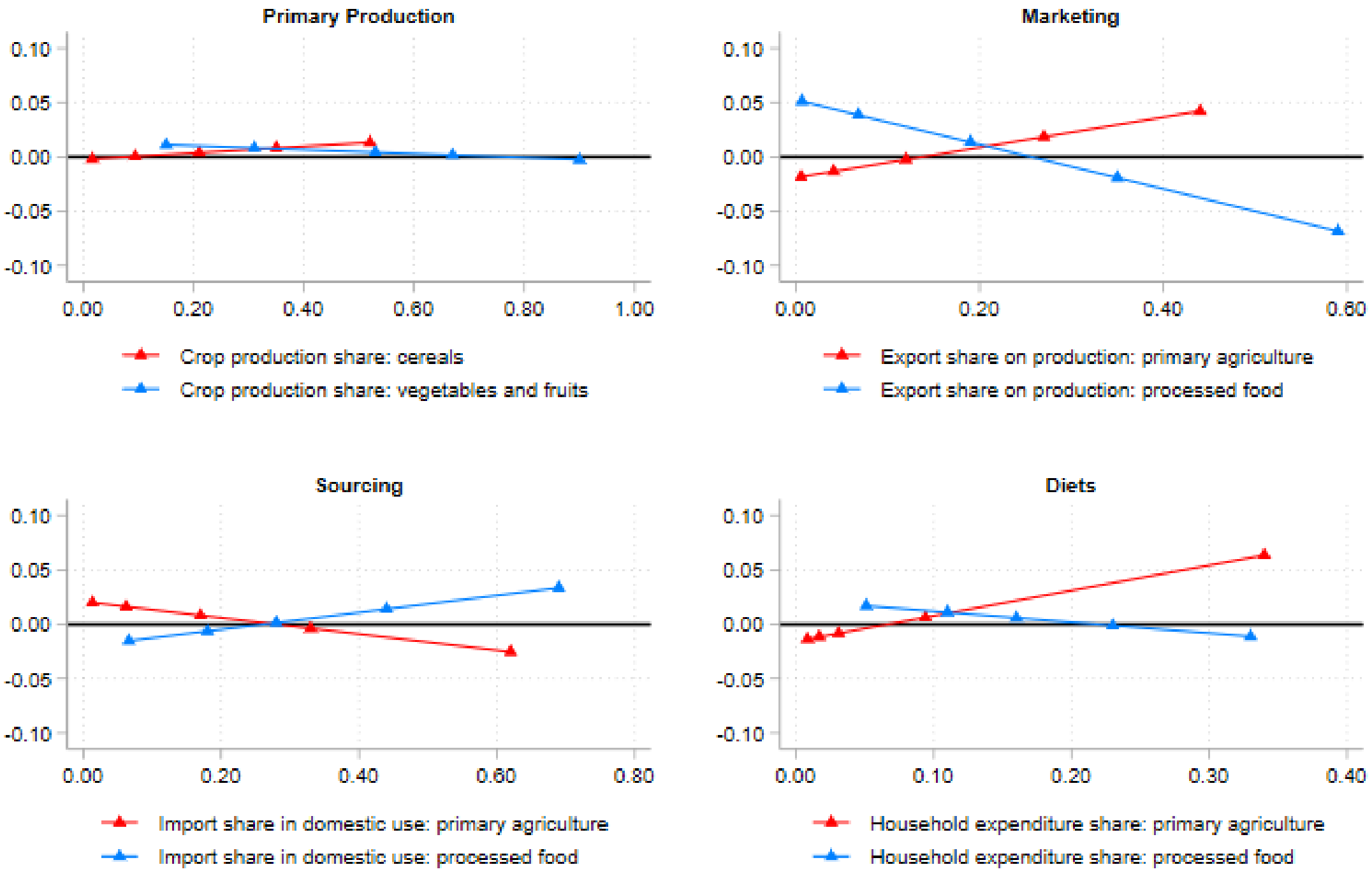

Notes: Own elaboration.

*The impact of food import price shocks on Calorie Intake* **(**Figure 15**):** food import price shocks are, in most cases, negatively related to Calorie Intake, and these impacts are conditioned by the diversification metrics:

- *Primary Production Scale:* the marginal effects curve at the cereals share is flat at around -0.09 and -0.1, being all these effects statistically significant. The impact of the food import price shocks is slightly increasing at the vegetables and fruit share, ranging from -0.15 to -0.07, and all are statistically significant except for the $95^{th}$ percentile.
- *Marketing scale:* the impact of these shocks is increasing in the food share, being negative and statistically significant at the $5^{th}$, $25^{th,}$ and $50^{th}$ percentiles (with values ranging between -0.24 and -0.12), and positive and statistically significant at the $95^{th}$ percentile, with an effect of 0.13. Meanwhile, the effects are all negative and statistically significant at the primary agriculture share, but flat at -0.09.
- *Sourcing scale:* the impact of these shocks is slightly increasing in the primary agriculture share, being negative and statistically significant except for the 95th percentile, with values of -0.13 and 0.07. On the contrary, the marginal effects are positive and statistically significant at the $5^{th}$ percentile of the food share, with a value of 0.09, whilst being negative and statistically significant at the $50^{th}$, $75^{th}$ and $95^{th}$ percentiles, with values ranging from -0.06 to -0.36.
- *Diets scale:* the impact of these shocks is increasing at the diet scale. The effects are negative, ranging between -0.13 and -0.09, and statistically significant except for the $95^{th}$ percentiles.

**Figure 15. Food Import Price Shocks on Calorie Intake**

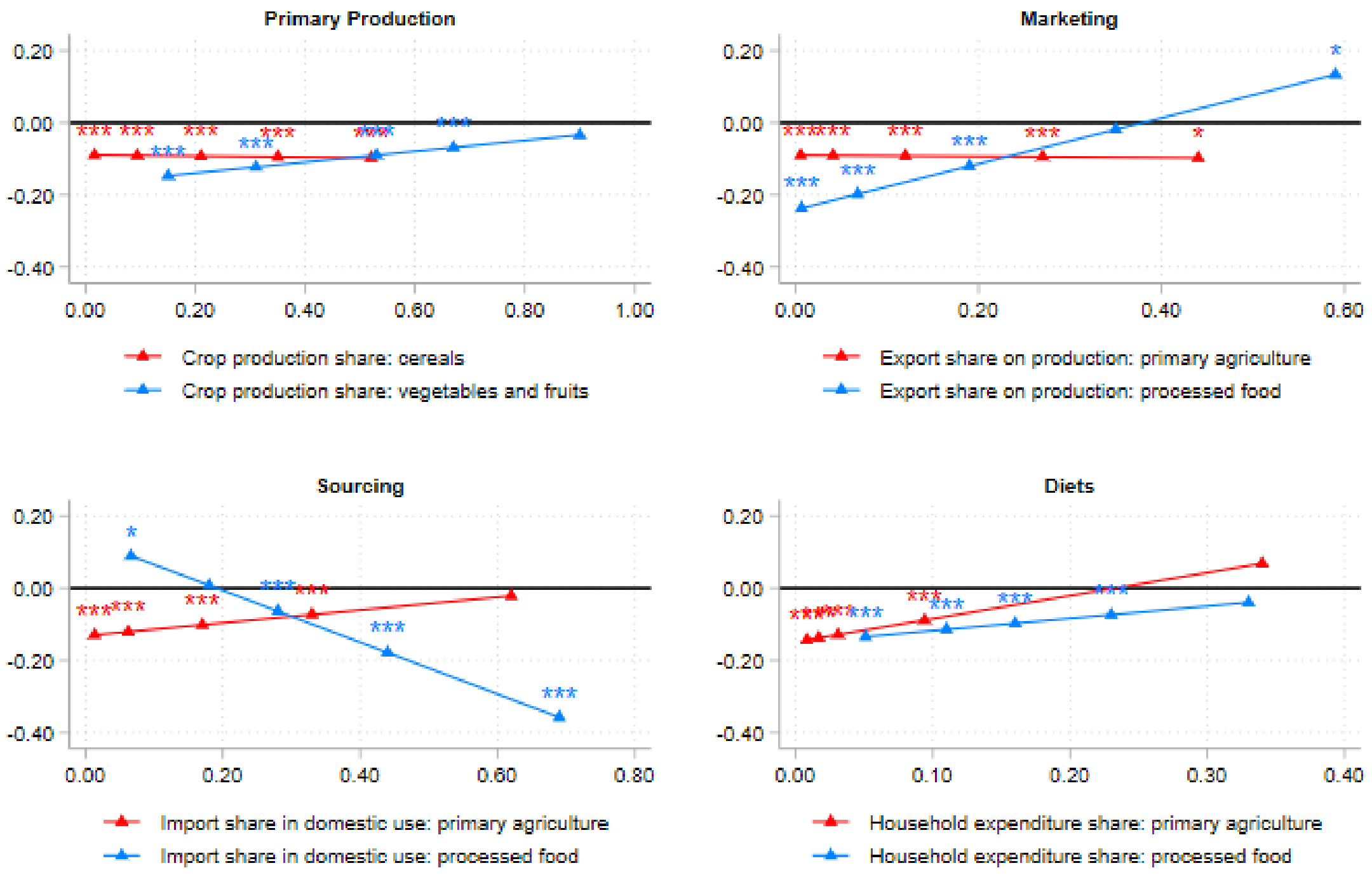

Notes: Own elaboration.

## 5. Discussion

Our findings suggest that domestic yield and import price shocks can affect impact metrics in opposite directions and that diversification across primary production, trade, and diets conditions the impacts of both types of shocks. The impact of diversification is not uniform; its conditioning role depends on shock origin and impact metric.

*Domestic crop yield shocks* are generally positively associated with *real GDP* and *calorie intake* (except for the negative nutritional responses to cereal shocks). At the *primary production scale*, as expected, the impacts of a specific crop shock are increasing in the share of such a crop on total crop production (e.g., cereal yield shocks exert stronger macroeconomic effects in cereal-specialized production systems, with marginal effects between 0.09 and 0.19 SD). In other words, crop specialization magnifies the sensitivity of real GDP and calorie intake to crop-specific yield shocks, while dampening cross-crop spillovers from other crops. At the *marketing scale,* cereal shock impacts are increasing in the export orientation of primary agriculture production, and decreasing in the export orientation of processed food. Vegetables and fruit shocks' impacts are slightly increasing in the export orientation of both products. At the *sourcing scale,* the opposite tends to occur: Cereal shock impacts are decreasing in the import dependence of primary agriculture use, and increasing in the import dependence of processed food use. Vegetables and fruit shocks' impacts are slightly decreasing in the import dependence of both products. Meanwhile, the impact of other crop shocks is not largely conditioned by the market diversification scale. At the *diet scale,* crop shock impacts are increasing in the household expenditure share of primary agriculture production (e.g., in diets heavily reliant on primary agriculture, cereal yield impacts could reach 0.20 SD, whilst vegetables and fruits impacts 0.7 SD). Cereal shocks' impacts are decreasing in the food share, while vegetable and fruit, and other crops shock impacts are slightly increasing in such a share.

Unlike other domestic shocks, the impact of cereal shocks on calorie intake differs significantly with respect to the impact on calorie intake. Cereal shocks negatively impact nutritional intake, and this effect is larger when processed food domestic use is highly dependent on imports, or when primary agriculture represents a considerable portion of household expenditure (above 10%). However, cereal shocks have a positive impact on calorie intake when the primary agriculture share of household expenditure is less than 5%.

*Import price shocks* exhibit pronounced sign reversals governed by structural thresholds in trade and consumption. Primary agricultural import price shocks have negative but modest effects on real GDP. They can occur when cereals account for a large portion of crop production (above 35%), or when processed food domestic use is less dependent on imports (below 30%), or when primary agriculture household expenditure share exceeds 30%. Meanwhile, processed food import price shocks do not affect real GDP.

Primary agricultural import price shocks have mixed effects on calorie intake. They tend to be negative when primary agriculture production is less export-oriented (below 15%), or its domestic use is highly dependent on its imports (higher than 30%), or when they represent a significant share of household demand (above 30%), or when processed food production is highly export-oriented (above 60%). On the contrary, these shocks have positive impacts on nutritional intake when primary agriculture production is more export-oriented (above 40%), or when processed food domestic use is highly dependent on imports (above 40%). In other words, import-dependent and inward-oriented food systems suffer caloric contractions during import price increases, whilst the opposite occurs in strongly export-oriented primary and processed food sectors.

Processed food import price shocks have generally negative effects on calorie intake, particularly when processed food production is less export-oriented (below 20%), or when its domestic use is highly dependent on imports (above 25%). On the contrary, these shocks could have positive effects on calorie intake when processed food production is more export-oriented (above 60%), or when its domestic use is not dependent on imports (below 10%).

In this way, we contributed to previous literature analyzing the role of food system diversification strategies in moderating the impacts of domestic and global shocks, which had focused on analyzing single diversification metrics in isolation and often in specific regions or production systems. In this paper, instead, we provided evidence on how diversification at different scales operates simultaneously to mediate the impacts of such shocks.

A central insight from our results is that diversification at one stage of the food value chain can either reinforce or neutralize vulnerabilities at another. For instance, higher shares of processed food exports and processed food consumption dampen the sensitivity of real GDP and calorie intake to domestic cereal shocks and primary agricultural import price shocks. However, high dependence on processed food imports creates an external vulnerability channel, amplifying caloric losses during global food price surges.

Our results should be taken with caution. First, we cannot determine where the changes in yields stem from. For instance, price peaks in input markets such as fuels, fertilizers, and other agrochemicals might reduce input use and decrease yields, while we assume that intermediate input use is hardly adjusting. Yield shocks might also stem, for instance, from completely disrupted supply chains in war conditions, where yield-increasing inputs might be hardly available, including irrigation water. Similarly, farmers might react to reduced rainfall by irrigating more area and increasing irrigation intensity per ha, letting us underestimate the cost of yield variability. Second, a major shortcut is that we are unable to measure the variability of pastureland yields. As is typical for large-scale models, many parameters are uncertain. For instance, the choice of a transformation elasticity of 0.10 in primary factor markets across non-agricultural activities and across animals is to some degree ad hoc. While sensitivity analysis could address some of the uncertainties, it is quite challenging from a computational viewpoint given the size of the model and the number of shocks and its implementation in the econometrics. Third, we miss a more granular analysis for sub-national regions or household groups. Aggregation in space clearly reduces the variance of crop yield (Finger, 2012). While this is unlikely to be relevant at the macro-level, it matters especially in subsistence systems, where food consumption depends on own-farm production, and limited market integration or credit access prevents households from buffering yield shocks; thus, regional averages can mask severe localized economic and nutritional crises.

# 6. Conclusions

By estimating conditional marginal effects across five quantiles of food system diversification, we find that diversification does not act as a uniform buffer to reduce exposure to domestic yield shocks and import price shocks due to yield shocks in the Rest of the World. Rather, different types of diversification have a stabilizing or amplifying role depending on the origin of the shock (domestic yield shock vs. import price shock), the impact metric, and the scale at which diversification occurs - primary production, international trade, or household diets.

Positive domestic crop yield shocks generally expand real GDP and nutritional intake, yet crop specialization or export-oriented primary agriculture amplifies macroeconomic and nutritional volatility, whereas diversification into processed food exports and balanced import structures dampens vulnerability. We find a sharp macroeconomic–nutritional divergence under cereal yield shocks: although positively associated with real GDP, cereal shocks reduce calorie intake whenever primary agriculture exceeds 10% of household expenditure or processed food consumption relies heavily on imports, turning nutritionally positive only when primary expenditure shares fall below 5%. Import price shocks primarily negatively affect caloric intake rather than aggregate output, with adverse nutritional impacts concentrated in economies heavily reliant on primary agricultural imports or unprocessed household diets. These findings demonstrate that food system resilience requires coordinated diversification across production, trade, and diets.

Given that the mediating role of diversification is not uniform, policy interventions must be calibrated on a country-by-country basis, paying attention to structural heterogeneities. Nonetheless, below we list five tentative priorities with regard to diversification policies based on our findings. First, reducing excessive primary production specialization limits exposure to domestic yield shocks. Second, expanding domestic food processing and reducing the reliance on imports dampens the adverse nutritional pass-through of cereal shocks. Third, economies with higher export orientation in primary agriculture or processed foods could benefit during import price spikes, but the opposite occurs under import price shocks; therefore, market integration should be carefully designed. Fourth, policymakers should prioritize domestic value-chain resilience and diversified import sourcing and export destinations. Finally, promoting diet diversification towards processed food products in economies where households allocate more than 10% - and especially over 30% - of their budget to primary agriculture, which suffer the sharpest caloric and income losses from both cereal yield shocks and agricultural import price shocks.

# Appendix A. Maps of drivers and diversification metrics

**Figure A 1. Map of standard deviation of relative yield changes for cereals, aggregated based on production value at benchmark**

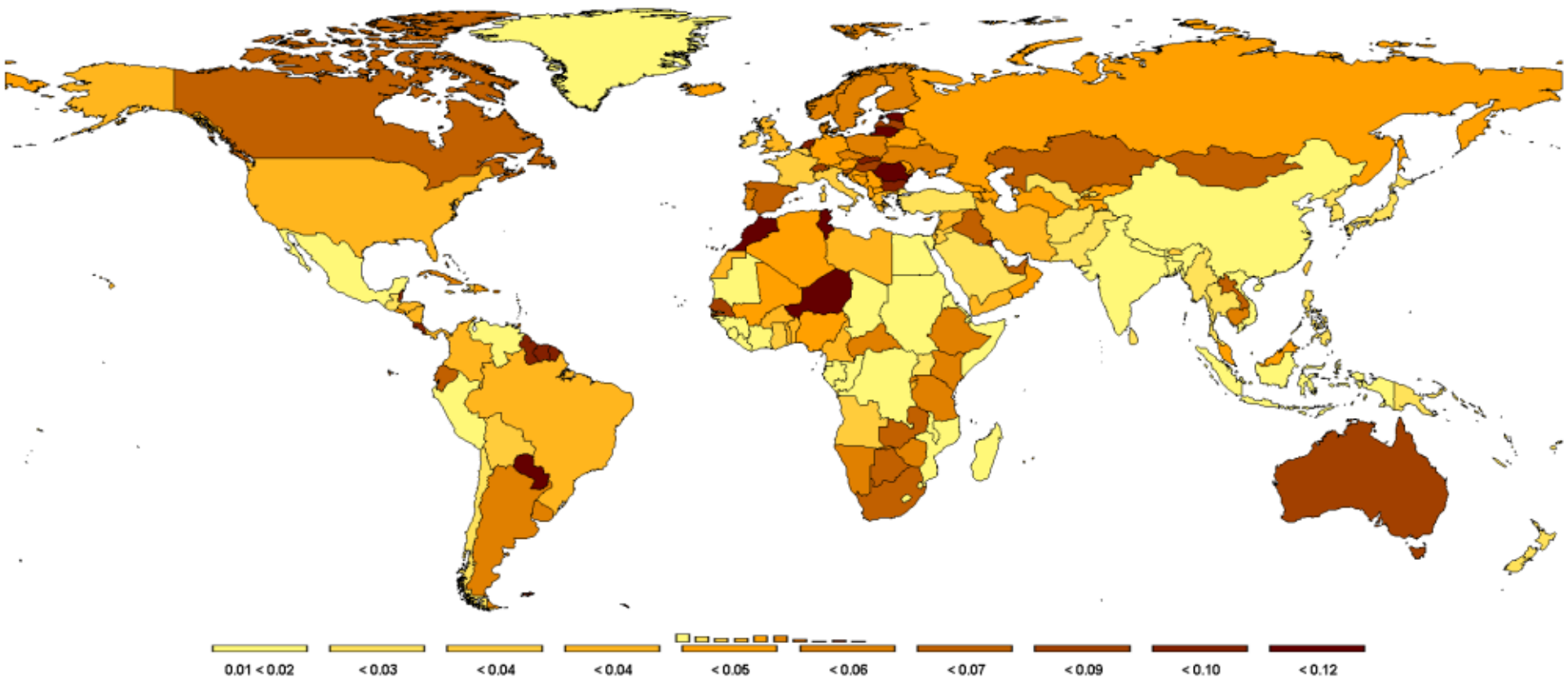

Notes: own elaboration.

**Figure A 2. Map of standard deviation of relative yield changes for fruits and vegetables, aggregation based on production value at benchmark**

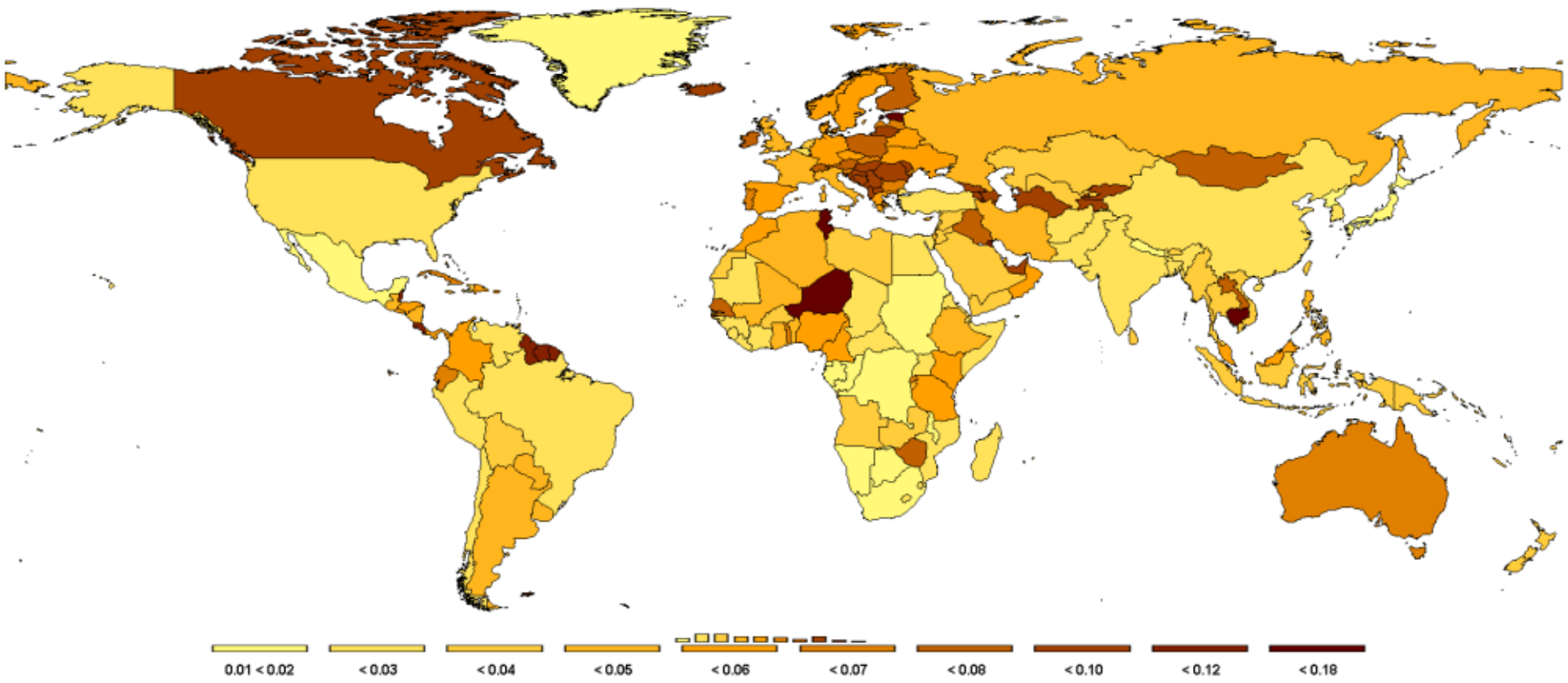

Notes: own elaboration.

**Figure A 3. Map of standard deviation of import price changes for other crops**

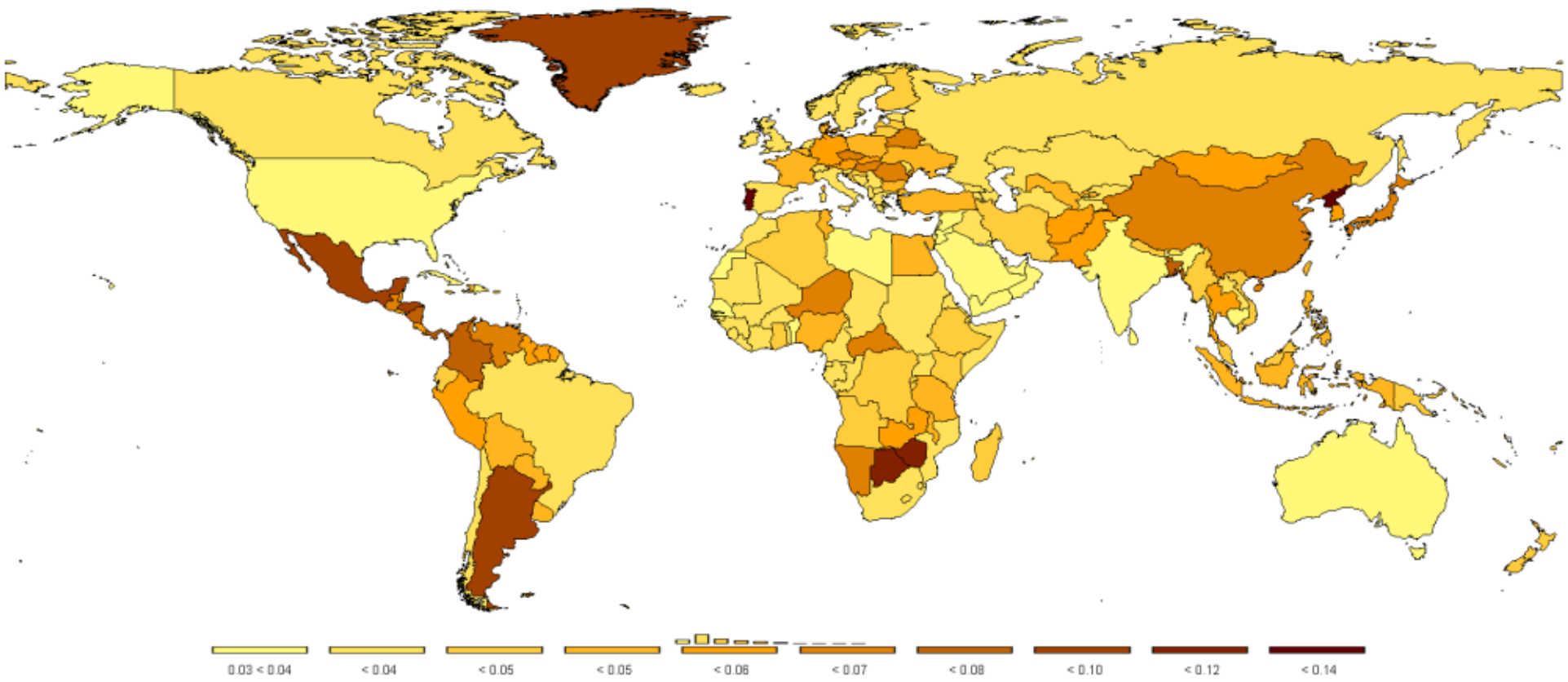

Notes: own elaboration, weighted with trade in USD at benchmark

**Figure A 4. Map of standard deviation of import prices of livestock**

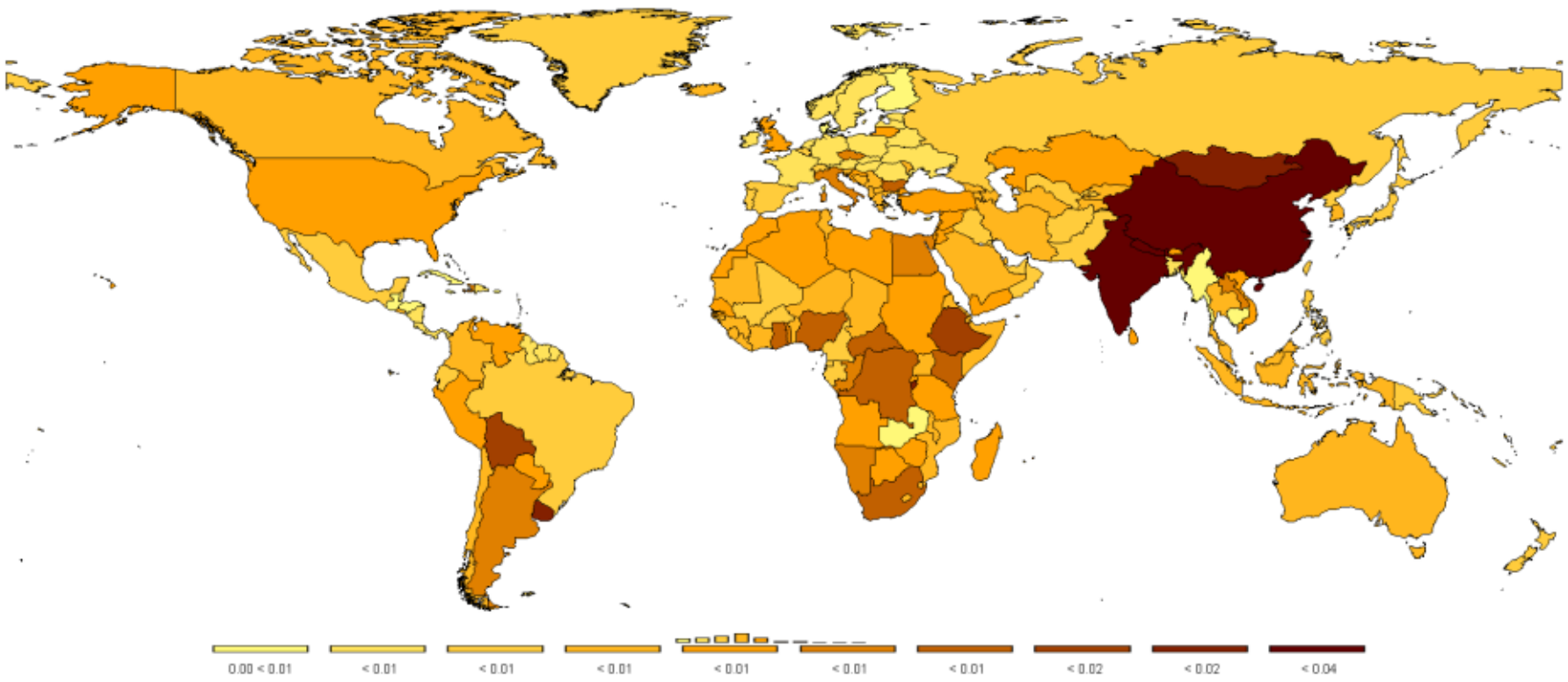

Notes: own elaboration, weighted with trade in USD at benchmark

**Figure A 5. Map of standard deviation of import prices of processed food**

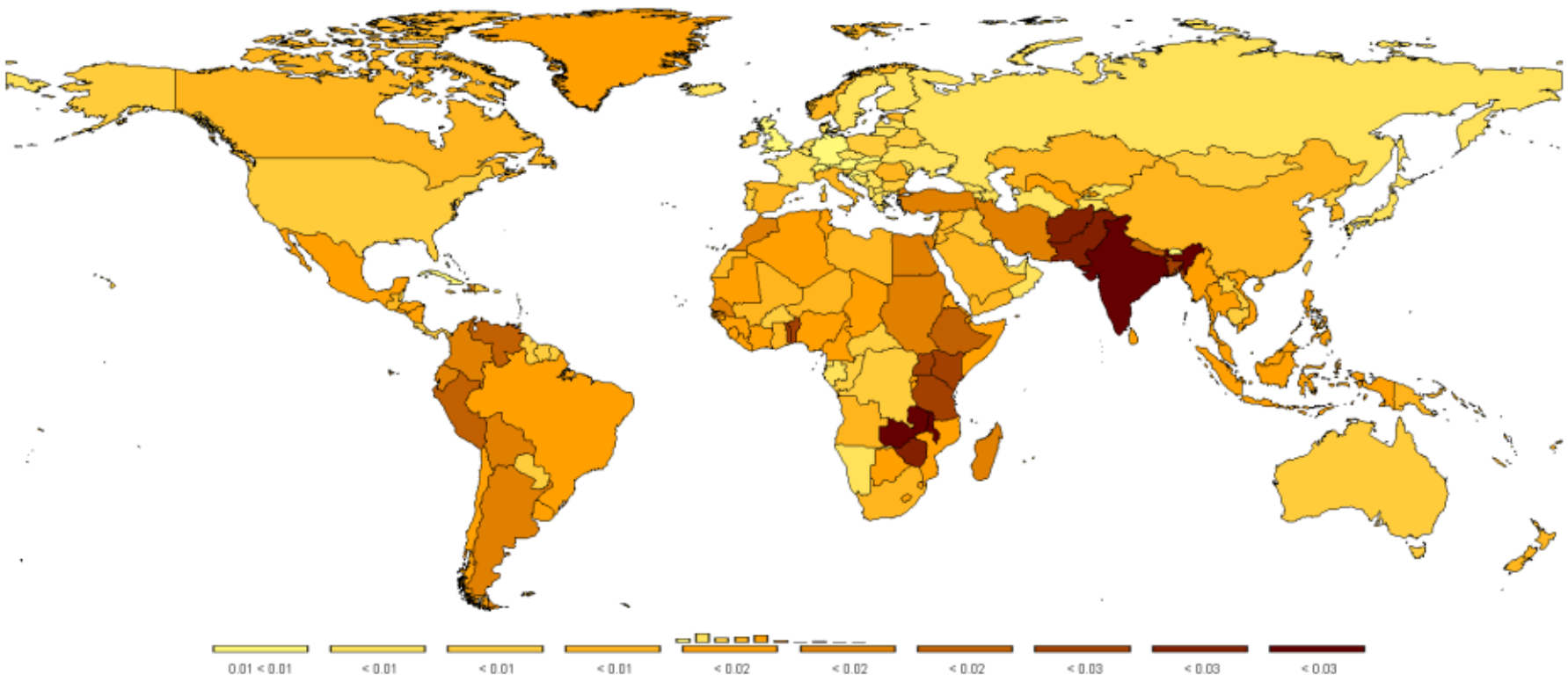

Notes: own elaboration, weighted with trade in USD at benchmark

**Figure A 6. Map of production value of cereals relative to total production value of crops**

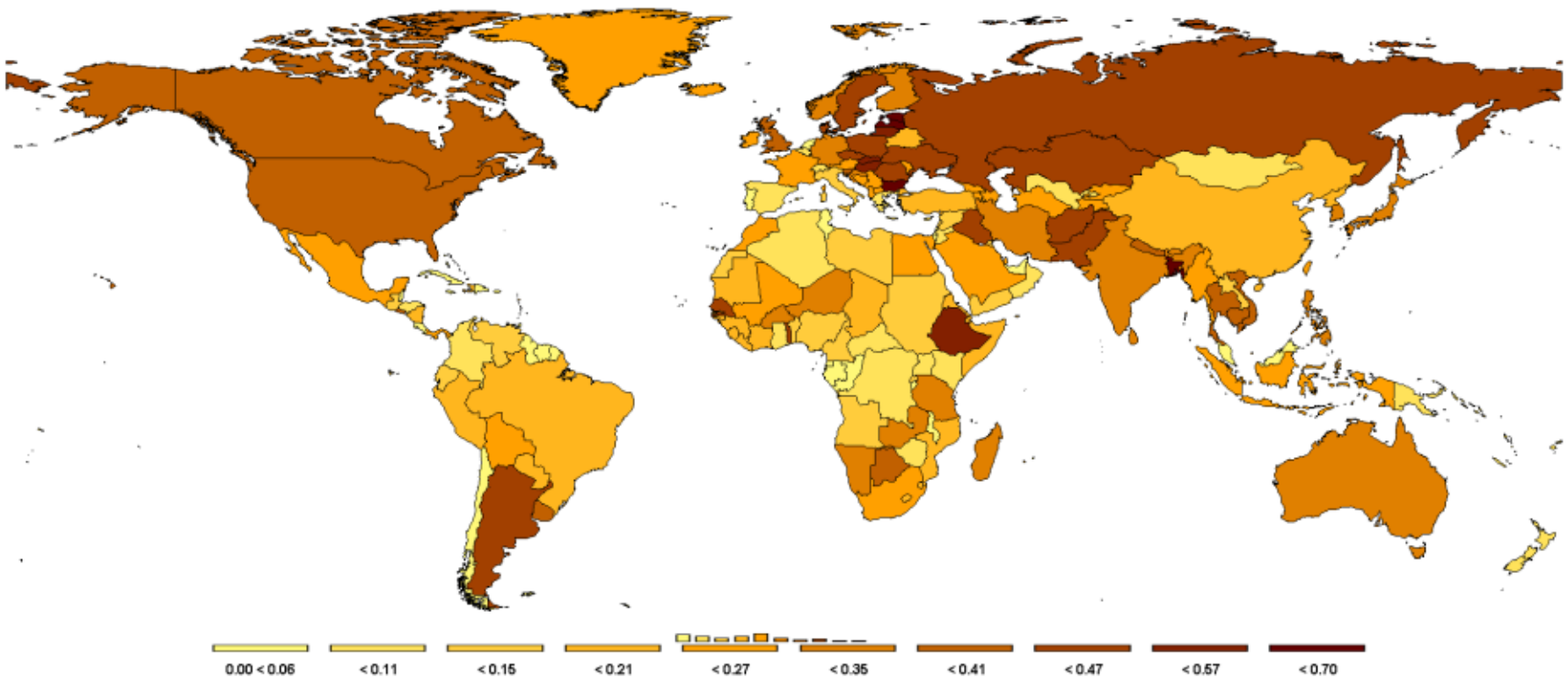

Notes: own elaboration. Weighted with production value in USD at benchmark.

**Figure A 7. Map of production value of fruits and vegetables relative to total production value of crops**

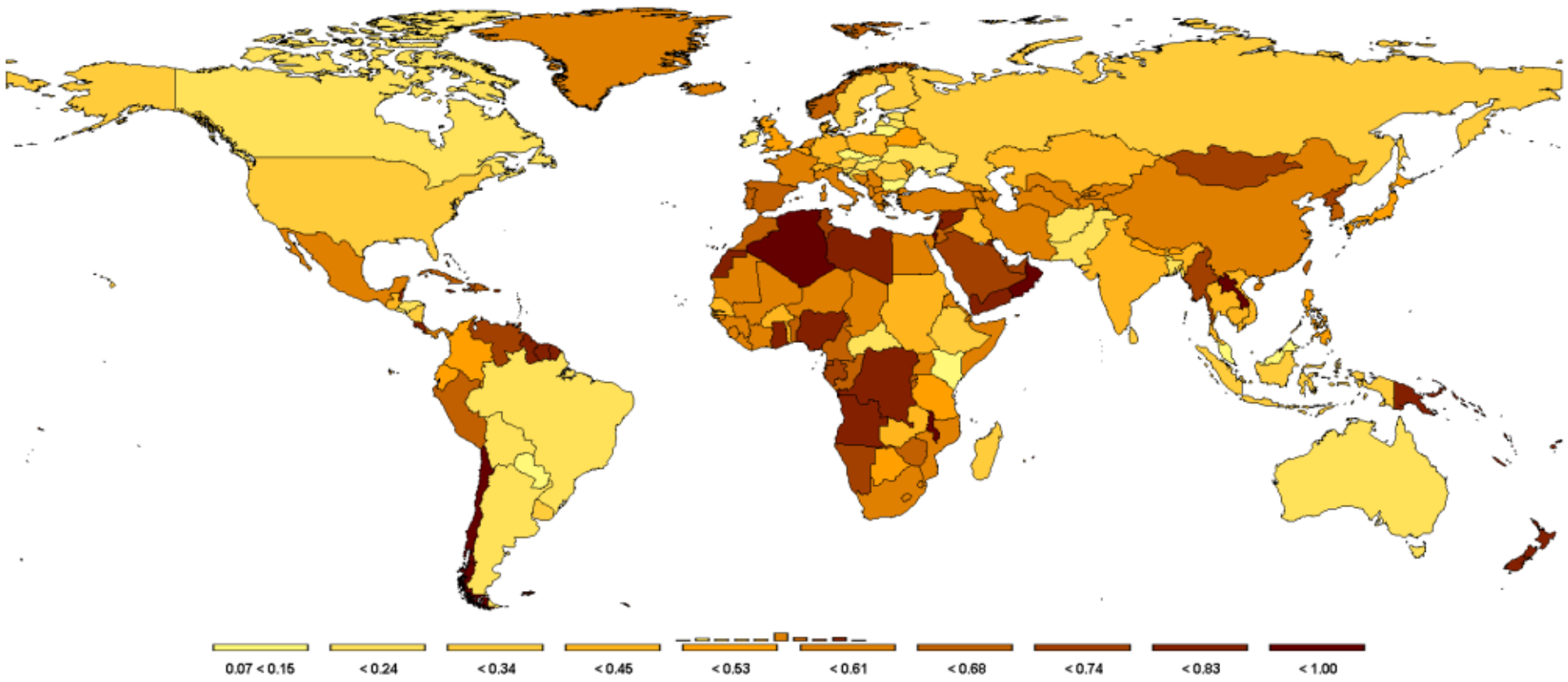

Notes: own elaboration. Weighted with production value in USD at benchmark.

**Figure A 8. Map of production value of other crops relative to total production value of crops**

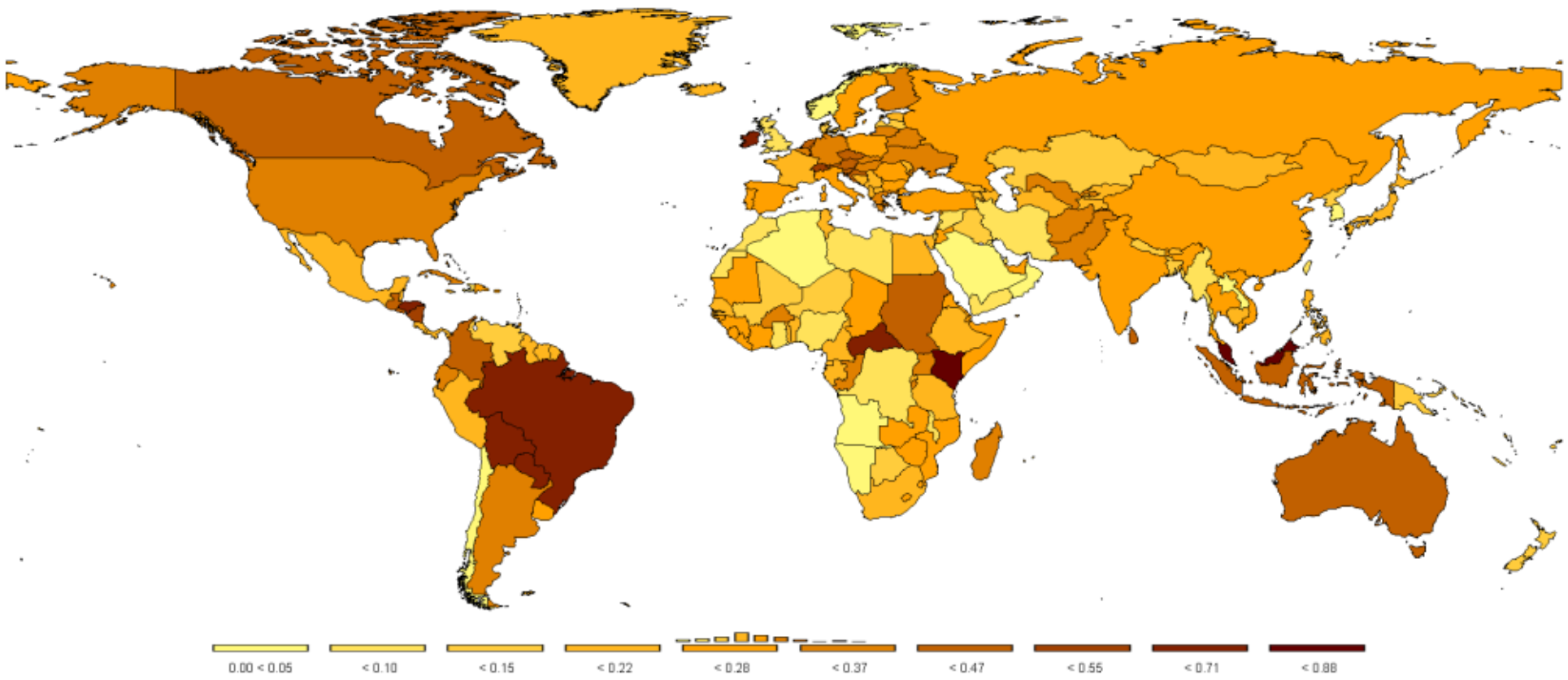

Notes: own elaboration. Weighted with production value in USD at benchmark.

**Figure A 9. Map of import of crops relative to domestic sales**

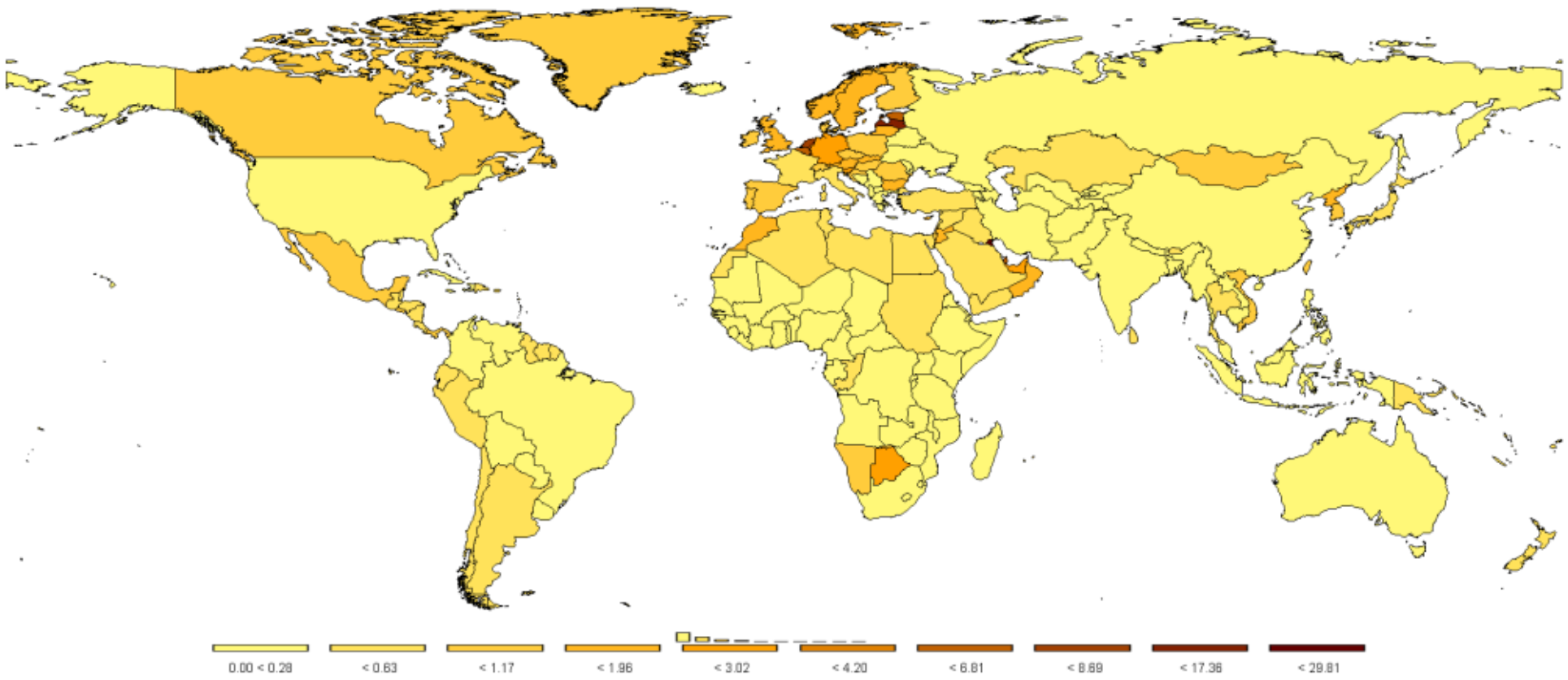

Notes: own elaboration.

**Figure A 10. Map of imports of livestock relative to domestic sales**

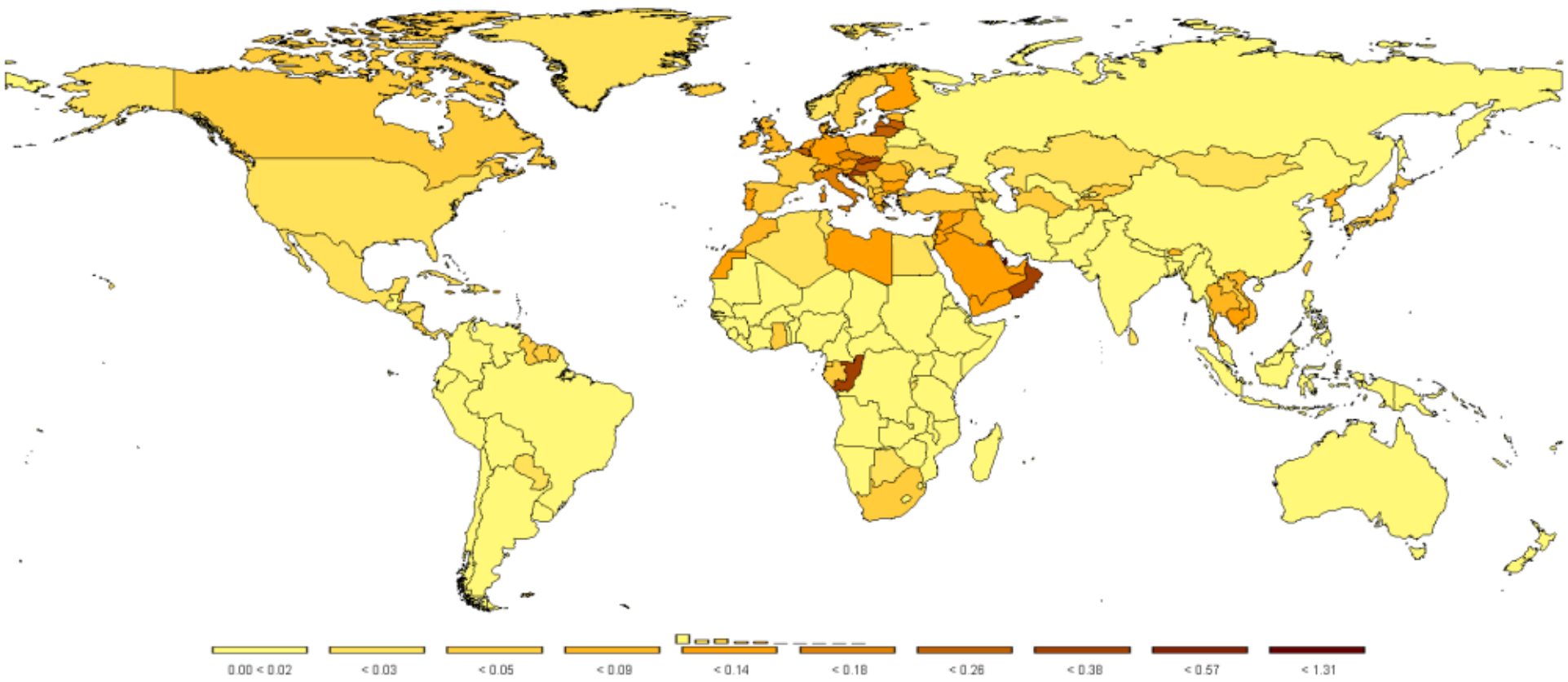

Notes: own elaboration.

**Figure A 11. Imports of processed food relative to domestic sales**

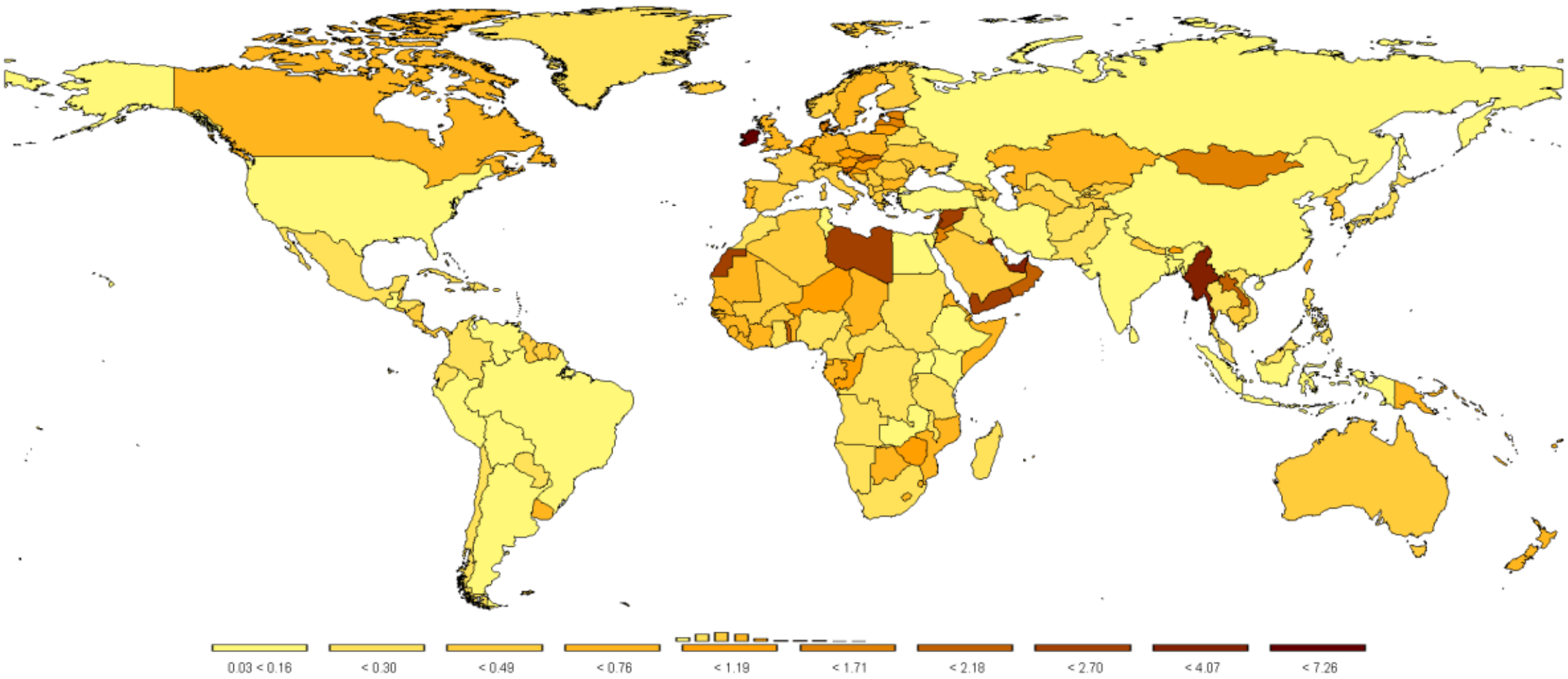

Notes: own elaboration.

**Figure A 12. Export share of crops in domestic production**

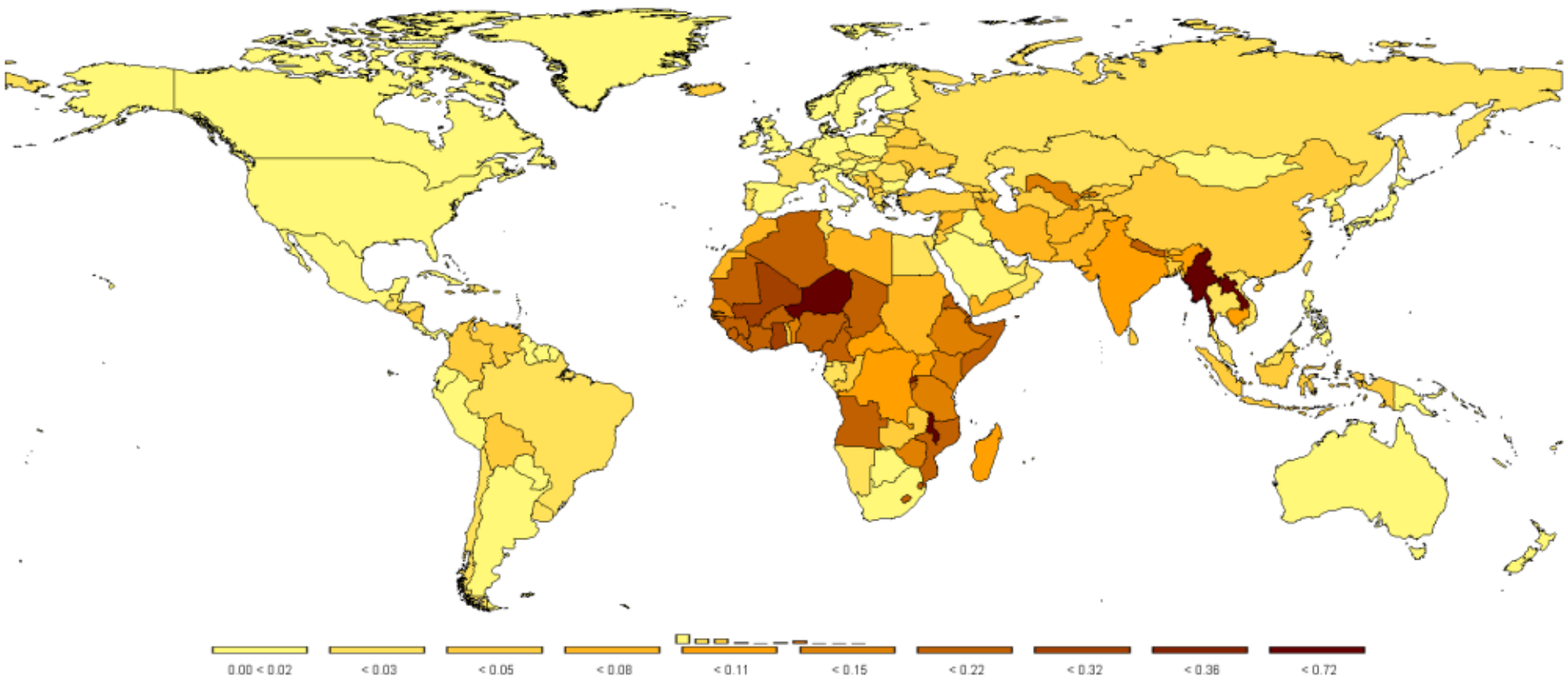

Notes: own elaboration.

**Figure A 13. Export share of animal products in domestic production**

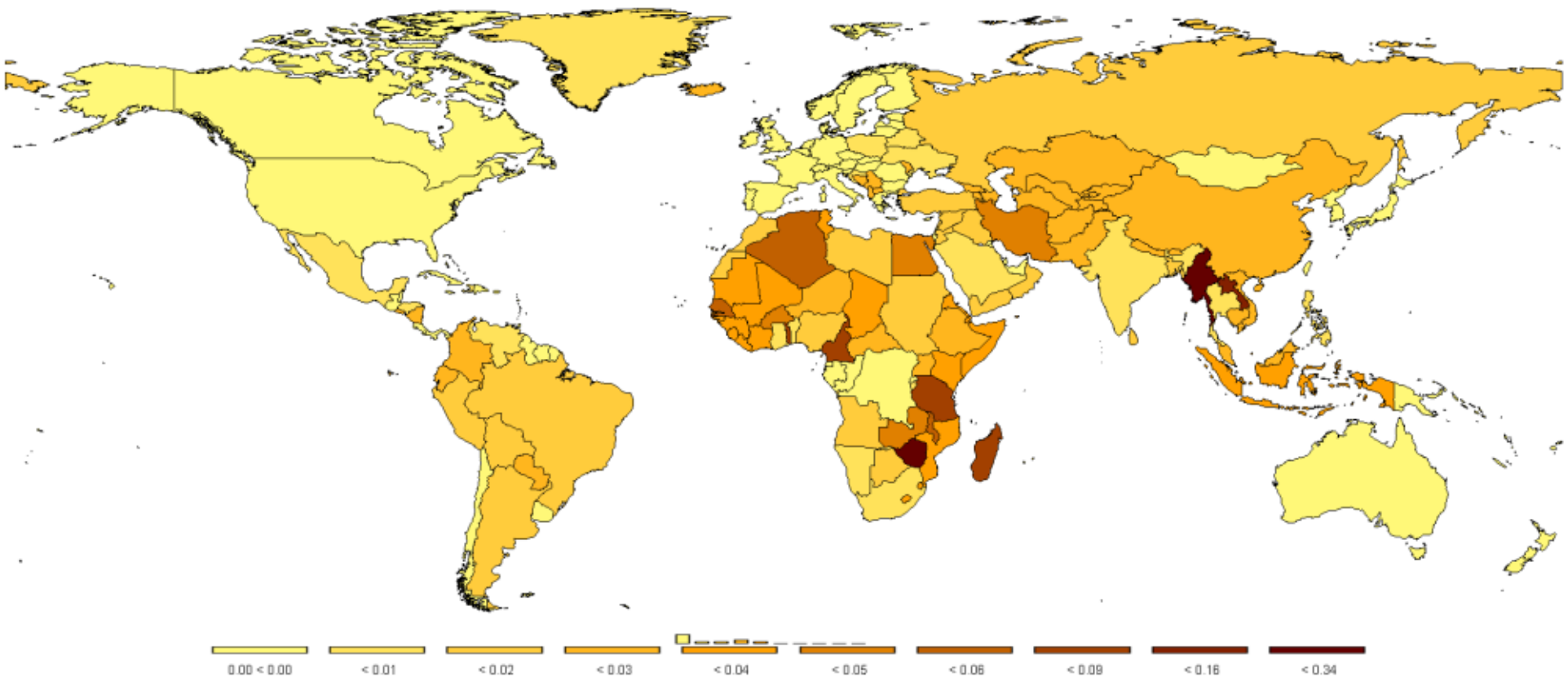

Notes: own elaboration.

**Figure A 14. Export share of processed food in domestic production**

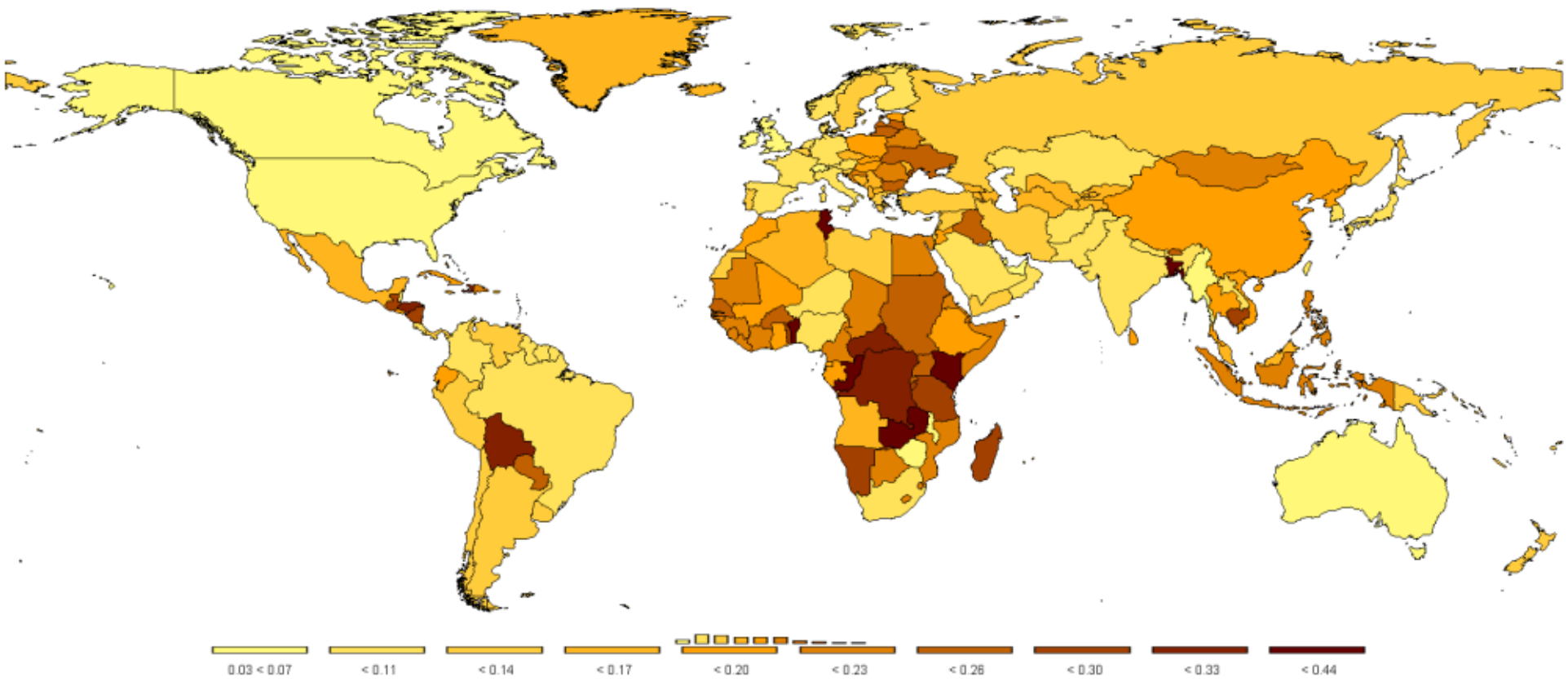

Notes: own elaboration.

**Figure A 15. Share of crops in total household expenditure**

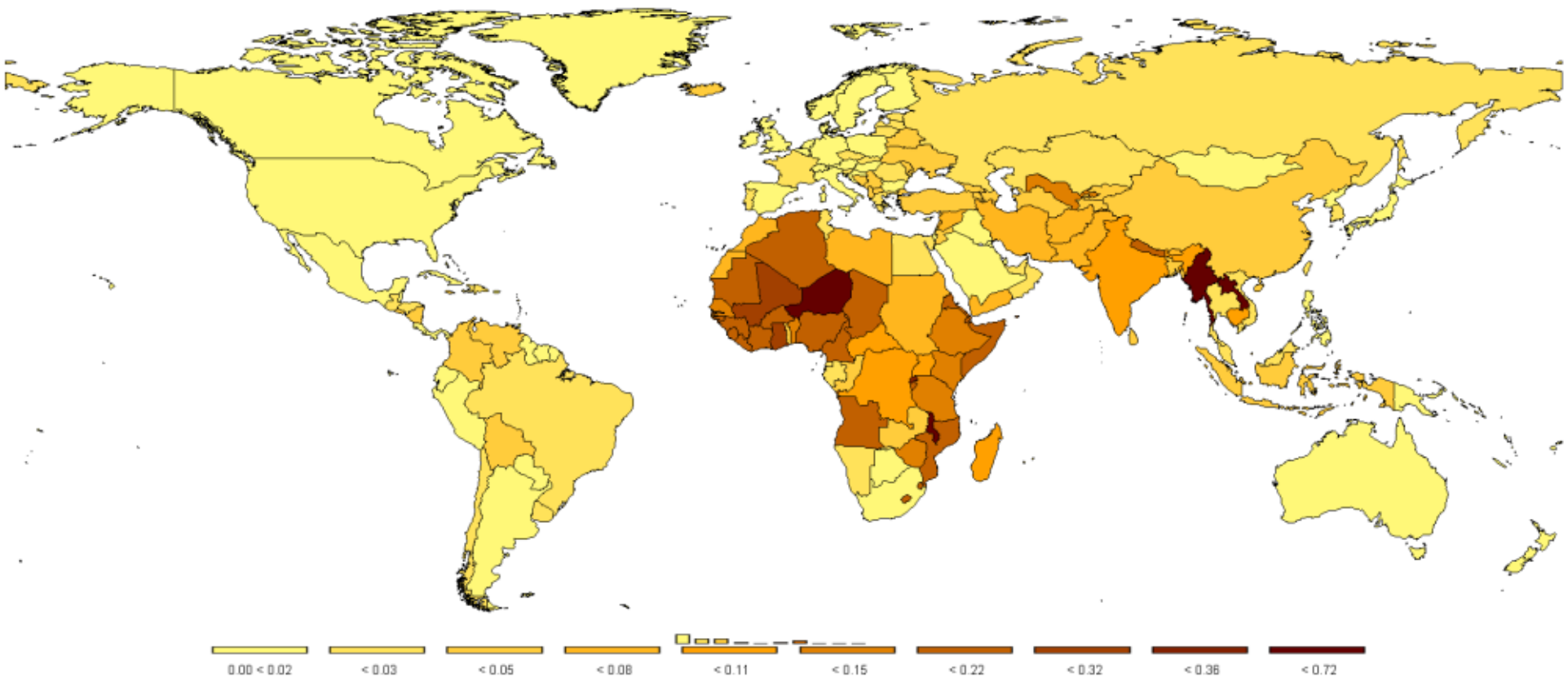

Notes: own elaboration.

**Figure A 16. Share of livestock, meat and dairy in total household expenditure**

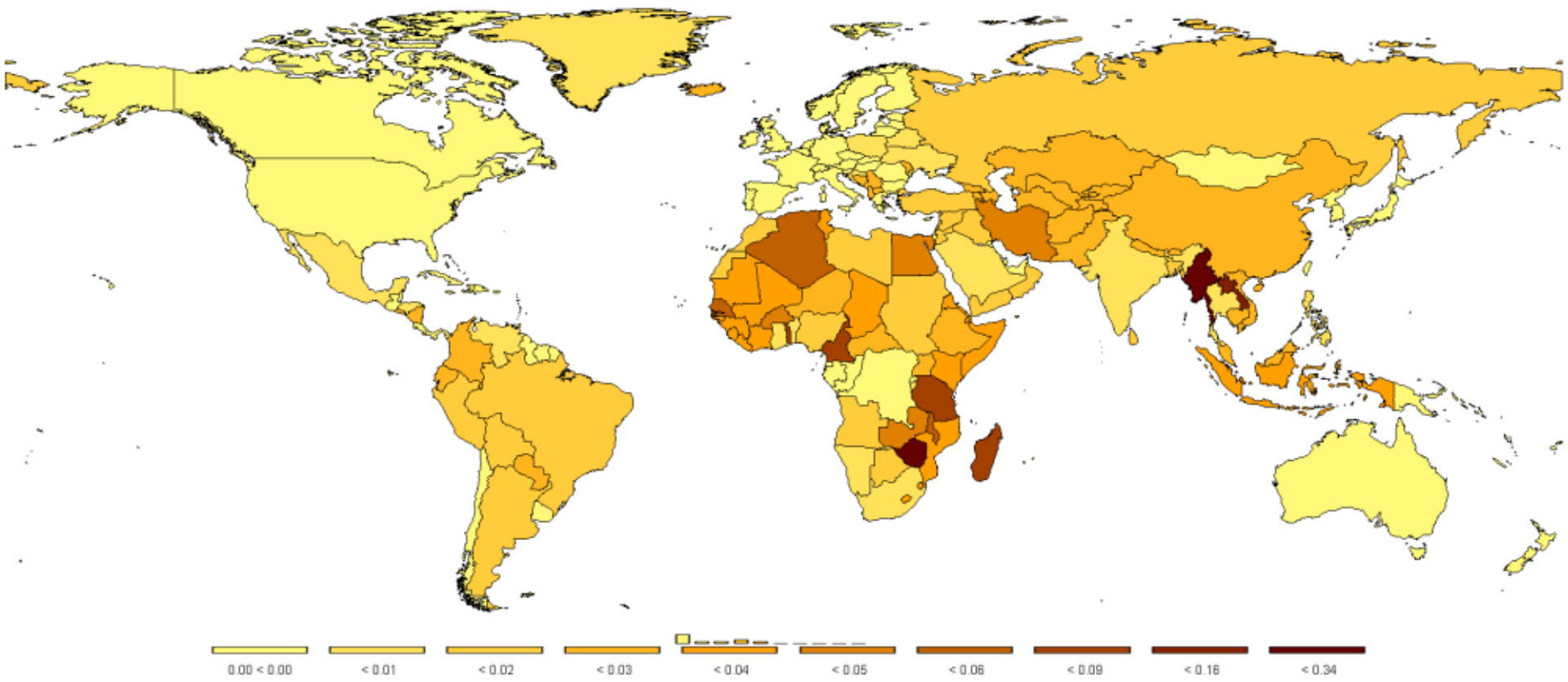

Notes: own elaboration.

**Figure A 17. Share of processed food in total household expenditure**

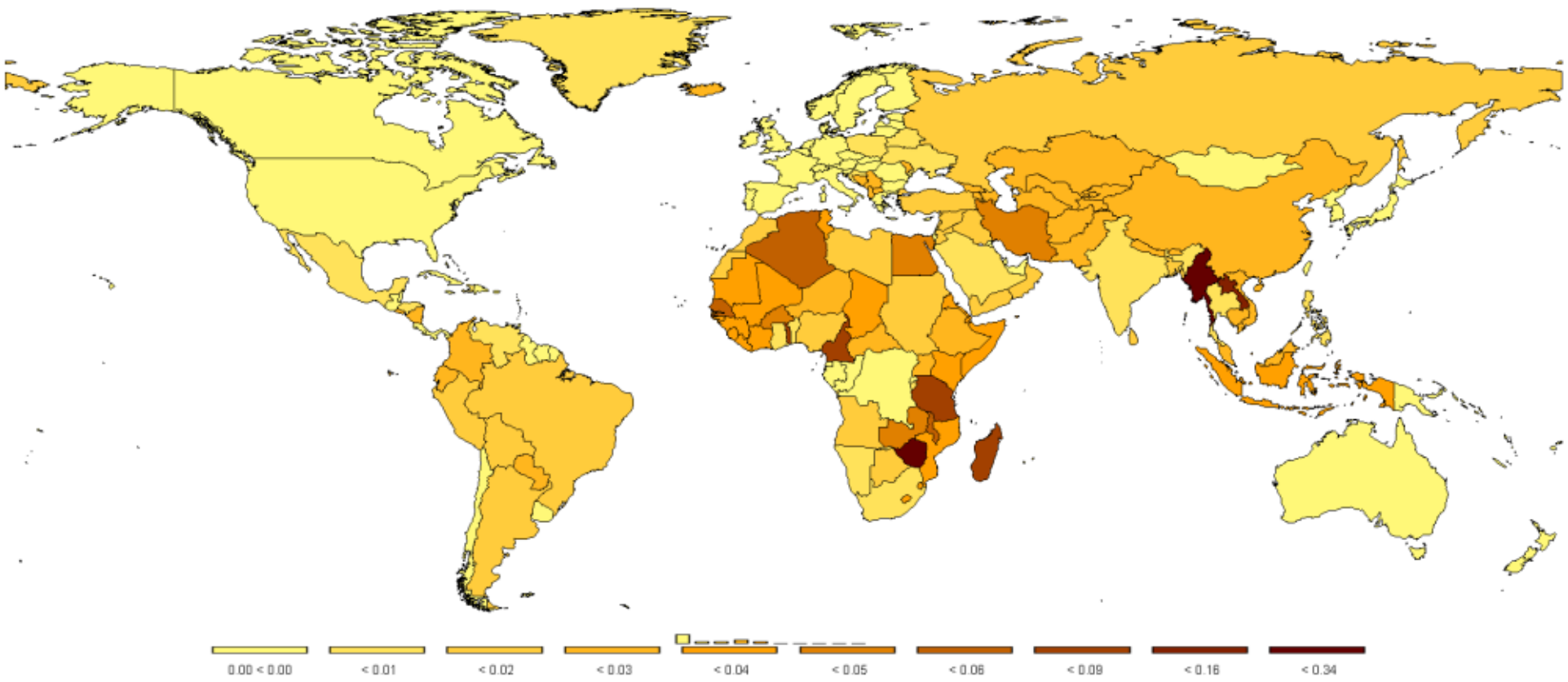

Notes: own elaboration.

**Figure A 18. Standard deviation of calories supply**

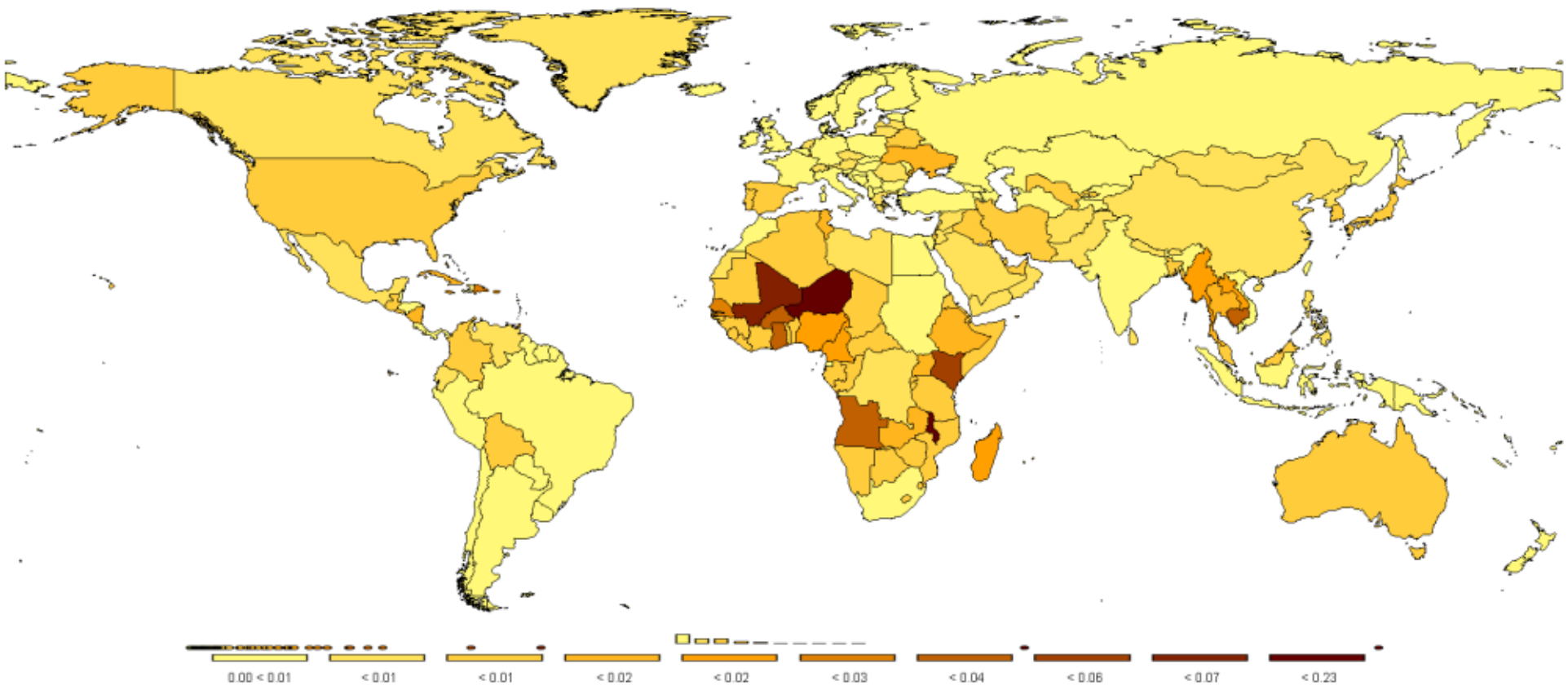

Notes: own elaboration.

**Figure A 19. Standard deviation of real GDP**

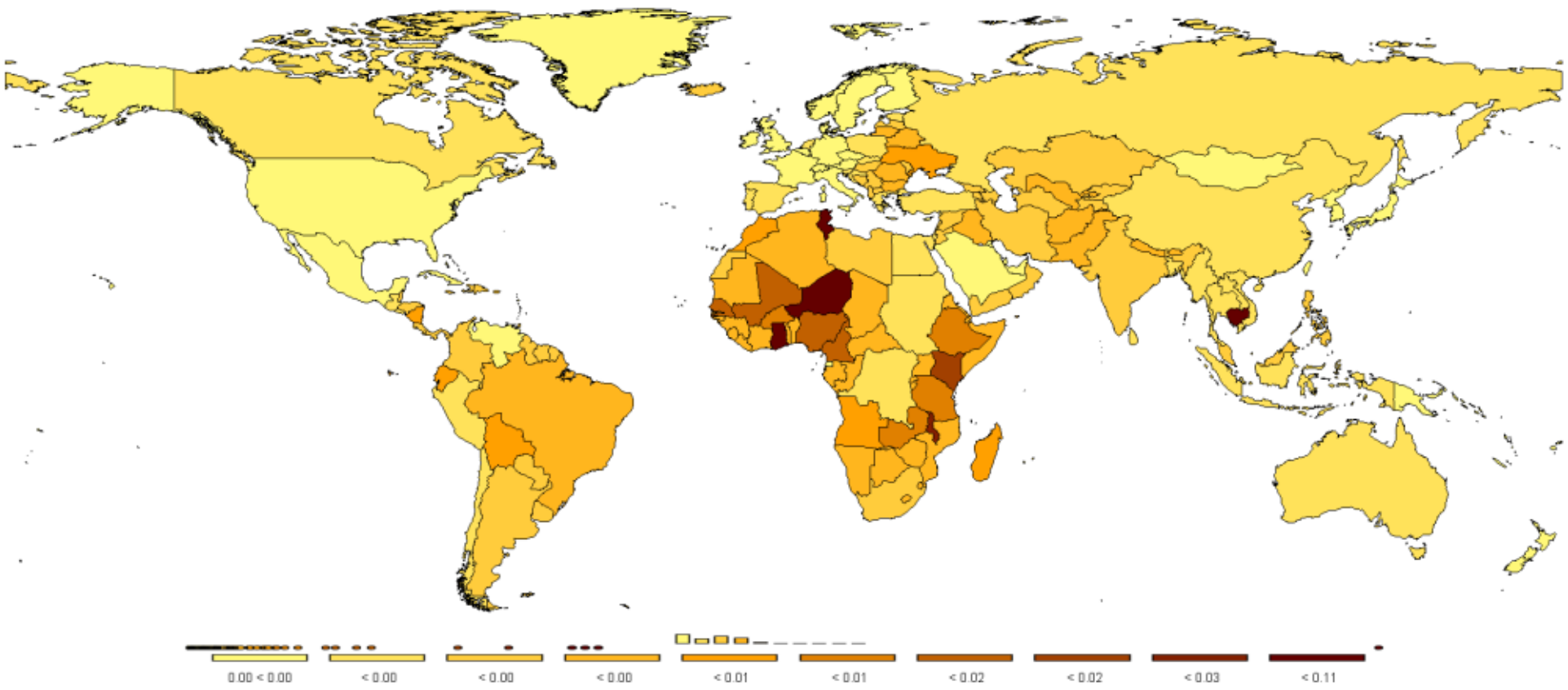

Notes: own elaboration.

# Appendix. B: Regression results

**Table B1. Variable labels**

| Variable name | Label |
| --- | --- |
| rgdp | Real GDP |
| cal | Households' calorie intake |
| xs_cere | Yield shock: cereals |
| xs_v_f | Yield shock: vegetables and fruits |
| xs_rest | Yield shock: other crops |
| xs_anim | Yield shock: livestock |
| xs_food | Yield shock: food |
| pmt_agr | Import price: primary agriculture |
| pmt_food | Import price: food |
| xs_share_cere | Crop production share: cereals |
| xs_share_v_f | Crop production share: vegetables and fruits |
| xmt_agr_share | Import share in domestic use: primary agriculture |
| xmt_food_share | Import share in domestic use: processed food |
| xet_agr_share | Export share on production: primary agriculture |
| xet_food_share | Export share on production: processed food |
| exp_agr_share | Household expenditure share: primary agriculture |
| exp_food_share | Household expenditure share: processed food |

Notes: own elaboration.

**Table B2. Regression Estimates – Impact Metrics**

| | (1) | (2) | (3) | (4) | (5) | (6) |
|---|---|---|---|---|---|---|
| VARIABLES | rgdp | rgdp | rgdp | cal | cal | cal |
| xs_cere | -0.001 | -0.001 | 0.031* | -0.048** | -0.048** | 0.115* |
| | (0.005) | (0.005) | (0.016) | (0.021) | (0.021) | (0.065) |
| xs_v_f | 0.043*** | 0.043*** | -0.053** | 0.121*** | 0.121*** | -0.104 |
| | (0.012) | (0.012) | (0.026) | (0.037) | (0.037) | (0.072) |
| xs_rest | 0.009* | 0.010* | 0.112*** | 0.023*** | 0.022*** | 0.102** |
| | (0.005) | (0.005) | (0.032) | (0.008) | (0.008) | (0.041) |
| xs_anim | 0.887** | 0.883** | -0.527 | -1.459 | -1.461 | -7.821** |
| | (0.437) | (0.435) | (1.104) | (1.947) | (1.931) | (3.429) |
| xs_food | 0.629*** | 0.619*** | 0.121 | 0.772*** | 0.801** | 0.548 |
| | (0.212) | (0.209) | (0.256) | (0.287) | (0.309) | (0.370) |
| pmt_agr | 0.015* | 0.013 | -0.015 | -0.046 | -0.042 | -0.086 |
| | (0.008) | (0.008) | (0.016) | (0.062) | (0.058) | (0.076) |
| pmt_food | 0.030 | 0.035 | 0.017 | -0.005 | -0.031 | -0.494** |
| | (0.037) | (0.037) | (0.057) | (0.147) | (0.139) | (0.223) |
| xs_share_cere | | 0.001 | 2.517* | | -0.002 | -0.618 |
| | | (0.001) | (1.471) | | (0.002) | (3.042) |
| xs_share_v_f | | 0.002 | 1.348 | | -0.001 | -6.359 |
| | | (0.001) | (1.655) | | (0.002) | (3.969) |
| xmt_agr_share | | -0.001 | 1.610 | | 0.005 | 10.994*** |
| | | (0.001) | (1.408) | | (0.005) | (4.078) |
| xmt_food_share | | -0.000 | -3.224*** | | -0.010 | -4.719 |
| | | (0.002) | (1.035) | | (0.008) | (3.216) |
| xet_agr_share | | -0.001 | -3.580*** | | 0.001 | -8.424** |
| | | (0.001) | (1.351) | | (0.003) | (3.557) |
| xet_food_share | | 0.002 | 3.667*** | | 0.002 | -1.851 |
| | | (0.002) | (1.322) | | (0.006) | (3.224) |
| exp_agr_share | | -0.008*** | -4.716*** | | 0.022 | 0.725 |
| | | (0.002) | (0.744) | | (0.015) | (2.894) |
| exp_food_share | | 0.001 | -7.290*** | | 0.007 | -22.674*** |
| | | (0.003) | (2.776) | | (0.005) | (8.048) |
| c.xs_share_cere#c.xs_cere | | | 0.047*** | | | -0.007 |
| | | | (0.017) | | | (0.065) |
| c.xs_share_cere#c.xs_v_f | | | 0.005 | | | 0.017 |
| | | | (0.018) | | | (0.088) |
| c.xs_share_cere#c.xs_rest | | | -0.131*** | | | -0.095** |
| | | | (0.035) | | | (0.038) |
| c.xs_share_cere#c.xs_anim | | | -2.375 | | | -0.650 |
| | | | (1.502) | | | (2.825) |
| c.xs_share_cere#c.xs_food | | | -0.055 | | | 1.305* |
| | | | (0.401) | | | (0.707) |
| c.xs_share_cere#c.pmt_agr | | | -0.035* | | | 0.079 |
| | | | (0.020) | | | (0.081) |
| c.xs_share_cere#c.pmt_food | | | 0.027 | | | -0.033 |
| | | | (0.059) | | | (0.211) |
| c.xs_share_v_f#c.xs_cere | | | -0.021* | | | 0.015 |
| | | | (0.012) | | | (0.066) |
| c.xs_share_v_f#c.xs_v_f | | | 0.064** | | | 0.132 |
| | | | (0.026) | | | (0.081) |
| c.xs_share_v_f#c.xs_rest | | | -0.132*** | | | -0.148*** |
| | | | (0.040) | | | (0.053) |
| c.xs_share_v_f#c.xs_anim | | | -1.233 | | | 6.144 |

| | | |
|---|---|---|
| | (1.494) | (3.845) |
| c.xs_share_v_f#c.xs_food | -0.000 | -0.172 |
| | (0.376) | (0.438) |
| c.xs_share_v_f#c.pmt_agr | -0.008 | 0.066 |
| | (0.021) | (0.085) |
| c.xs_share_v_f#c.pmt_food | -0.016 | 0.320 |
| | (0.048) | (0.205) |
| c.xmt_agr_share#c.xs_cere | -0.020 | 0.059 |
| | (0.013) | (0.061) |
| c.xmt_agr_share#c.xs_v_f | -0.023 | -0.090 |
| | (0.026) | (0.055) |
| c.xmt_agr_share#c.xs_rest | 0.014 | 0.009 |
| | (0.023) | (0.050) |
| c.xmt_agr_share#c.xs_anim | -1.739 | -11.746*** |
| | (1.197) | (3.852) |
| c.xmt_agr_share#c.xs_food | 0.257 | 0.874 |
| | (0.739) | (1.024) |
| c.xmt_agr_share#c.pmt_agr | -0.033 | -0.471*** |
| | (0.034) | (0.133) |
| c.xmt_agr_share#c.pmt_food | -0.067 | 0.376 |
| | (0.116) | (0.369) |
| c.xmt_food_share#c.xs_cere | 0.006 | -0.206** |
| | (0.030) | (0.103) |
| c.xmt_food_share#c.xs_v_f | -0.008 | 0.111 |
| | (0.045) | (0.085) |
| c.xmt_food_share#c.xs_rest | -0.020 | 0.048 |
| | (0.021) | (0.062) |
| c.xmt_food_share#c.xs_anim | 3.404*** | 6.863** |
| | (0.967) | (2.994) |
| c.xmt_food_share#c.xs_food | -0.286 | -1.036 |
| | (0.379) | (0.845) |
| c.xmt_food_share#c.pmt_agr | 0.057 | 0.451*** |
| | (0.045) | (0.143) |
| c.xmt_food_share#c.pmt_food | 0.070 | -1.519*** |
| | (0.151) | (0.457) |
| c.xet_agr_share#c.xs_cere | 0.011 | -0.216** |
| | (0.031) | (0.105) |
| c.xet_agr_share#c.xs_v_f | 0.047* | 0.179** |
| | (0.025) | (0.069) |
| c.xet_agr_share#c.xs_rest | -0.043* | -0.044 |
| | (0.023) | (0.047) |
| c.xet_agr_share#c.xs_anim | 2.317* | 7.884** |
| | (1.314) | (3.488) |
| c.xet_agr_share#c.xs_food | 1.125*** | 0.340 |
| | (0.422) | (0.641) |
| c.xet_agr_share#c.pmt_agr | -0.000 | 0.313*** |
| | (0.033) | (0.105) |
| c.xet_agr_share#c.pmt_food | 0.124 | -0.035 |
| | (0.090) | (0.371) |
| c.xet_food_share#c.xs_cere | -0.044 | 0.164 |
| | (0.040) | (0.124) |
| c.xet_food_share#c.xs_v_f | 0.031 | -0.067 |
| | (0.059) | (0.111) |
| c.xet_food_share#c.xs_rest | -0.002 | -0.036 |
| | (0.018) | (0.062) |

| | | | | | | |
|---|---|---|---|---|---|---|
| c.xet_food_share#c.xs_anim | | | -2.014* | | | 2.023 |
| | | | (1.092) | | | (3.036) |
| c.xet_food_share#c.xs_food | | | -1.468*** | | | -1.210 |
| | | | (0.447) | | | (0.890) |
| c.xet_food_share#c.pmt_agr | | | 0.013 | | | -0.367*** |
| | | | (0.048) | | | (0.115) |
| c.xet_food_share#c.pmt_food | | | -0.183 | | | 1.345*** |
| | | | (0.124) | | | (0.461) |
| c.exp_agr_share#c.xs_cere | | | 0.054 | | | -1.277*** |
| | | | (0.064) | | | (0.262) |
| c.exp_agr_share#c.xs_v_f | | | 0.456*** | | | 1.143*** |
| | | | (0.093) | | | (0.220) |
| c.exp_agr_share#c.xs_rest | | | 0.090*** | | | 0.031 |
| | | | (0.028) | | | (0.120) |
| c.exp_agr_share#c.xs_anim | | | 2.448*** | | | -1.958 |
| | | | (0.739) | | | (2.340) |
| c.exp_agr_share#c.xs_food | | | 1.557*** | | | 0.438 |
| | | | (0.400) | | | (0.794) |
| c.exp_agr_share#c.pmt_agr | | | -0.103** | | | -0.437*** |
| | | | (0.046) | | | (0.138) |
| c.exp_agr_share#c.pmt_food | | | 0.208 | | | 1.351*** |
| | | | (0.128) | | | (0.485) |
| c.exp_food_share#c.xs_cere | | | -0.083*** | | | -0.023 |
| | | | (0.030) | | | (0.117) |
| c.exp_food_share#c.xs_v_f | | | 0.064 | | | -0.070 |
| | | | (0.087) | | | (0.131) |
| c.exp_food_share#c.xs_rest | | | 0.072 | | | 0.061 |
| | | | (0.052) | | | (0.109) |
| c.exp_food_share#c.xs_anim | | | 6.581*** | | | 22.841*** |
| | | | (2.447) | | | (7.998) |
| c.exp_food_share#c.xs_food | | | 0.641 | | | -1.114 |
| | | | (0.868) | | | (0.974) |
| c.exp_food_share#c.pmt_agr | | | 0.104** | | | 0.261* |
| | | | (0.048) | | | (0.151) |
| c.exp_food_share#c.pmt_food | | | -0.090 | | | 0.719 |
| | | | (0.144) | | | (0.473) |
| | | | | | | |
| Observations | 5,200 | 5,200 | 5,200 | 5,200 | 5,200 | 5,200 |
| r2_a | 0.486 | 0.490 | 0.867 | 0.180 | 0.188 | 0.718 |

Notes: own elaboration. See Table B1 for the variable labels. Robust standard errors in parentheses. *** $p<0.01$, ** $p<0.05$, * $p<0.1$.

# Table B3. Marginal Effects – Dependent Variable = Real GDP

| | p5 | p25 | p50 | p75 | p95 |
|---|---|---|---|---|---|
| **Diversification metric: Share of crop production: cereals** | 0.016 | 0.094 | 0.210 | 0.350 | 0.520 |
| **Shock = Yield shock: cereals** | 0.009 | 0.037* | 0.079*** | 0.130*** | 0.191*** |
| **Shock = Yield shock: vegetables and fruits** | 0.171*** | 0.173*** | 0.176*** | 0.179*** | 0.183*** |
| **Shock = Yield shock: other crops** | 0.293*** | 0.236*** | 0.151*** | 0.048*** | -0.078* |
| **Shock = Import price: primary agriculture** | 0.014 | 0.003 | -0.013 | -0.032* | -0.055** |
| **Shock = Import price: food** | -0.002 | 0.000 | 0.004 | 0.008 | 0.013 |
| | | | | | |
| **Diversification metric: Share of crop production: vegetables and fruits** | 0.150 | 0.310 | 0.530 | 0.670 | 0.900 |
| **Shock = Yield shock: cereals** | 0.144*** | 0.119*** | 0.084*** | 0.062*** | 0.026 |
| **Shock = Yield shock: vegetables and fruits** | 0.072* | 0.118*** | 0.182*** | 0.223*** | 0.290*** |
| **Shock = Yield shock: other crops** | 0.398*** | 0.280*** | 0.117*** | 0.013 | -0.158** |
| **Shock = Import price: primary agriculture** | -0.005 | -0.010 | -0.017 | -0.021 | -0.028 |
| **Shock = Import price: food** | 0.011 | 0.008 | 0.004 | 0.002 | -0.002 |
| | | | | | |
| **Diversification metric: Share of Imports in domestic use: primary agriculture** | 0.013 | 0.062 | 0.170 | 0.330 | 0.620 |
| **Shock = Yield shock: cereals** | 0.119*** | 0.111*** | 0.095*** | 0.071*** | 0.027 |
| **Shock = Yield shock: vegetables and fruits** | 0.197*** | 0.192*** | 0.181*** | 0.164*** | 0.134** |
| **Shock = Yield shock: other crops** | 0.117*** | 0.121*** | 0.129*** | 0.141*** | 0.164*** |
| **Shock = Import price: primary agriculture** | 0.010 | 0.004 | -0.010 | -0.030 | -0.068 |
| **Shock = Import price: food** | 0.020 | 0.016 | 0.008 | -0.004 | -0.025 |
| | | | | | |
| **Diversification metric: Share of Imports in domestic use: processed food** | 0.066 | 0.180 | 0.280 | 0.440 | 0.690 |
| **Shock = Yield shock: cereals** | 0.075 | 0.081*** | 0.086*** | 0.094** | 0.106 |
| **Shock = Yield shock: vegetables and fruits** | 0.185*** | 0.181*** | 0.178*** | 0.172*** | 0.163** |
| **Shock = Yield shock: other crops** | 0.161*** | 0.148*** | 0.137*** | 0.119*** | 0.092** |
| **Shock = Import price: primary agriculture** | -0.072* | -0.047* | -0.025* | 0.010 | 0.065 |
| **Shock = Import price: food** | -0.015 | -0.006 | 0.002 | 0.014 | 0.033 |
| | | | | | |
| **Diversification metric: Export share on production: primary agriculture** | 0.006 | 0.041 | 0.120 | 0.270 | 0.440 |
| **Shock = Yield shock: cereals** | 0.073** | 0.077*** | 0.083*** | 0.096*** | 0.111 |
| **Shock = Yield shock: vegetables and fruits** | 0.141*** | 0.148*** | 0.165*** | 0.197*** | 0.234*** |
| **Shock = Yield shock: other crops** | 0.173*** | 0.164*** | 0.145*** | 0.108*** | 0.067** |
| **Shock = Import price: primary agriculture** | -0.016 | -0.016 | -0.016 | -0.016 | -0.016 |
| **Shock = Import price: food** | -0.018 | -0.013 | -0.002 | 0.018 | 0.042 |
| | | | | | |
| **Diversification metric: Export share on production: processed food** | 0.007 | 0.068 | 0.190 | 0.350 | 0.590 |
| **Shock = Yield shock: cereals** | 0.165** | 0.144** | 0.103*** | 0.048 | -0.033 |
| **Shock = Yield shock: vegetables and fruits** | 0.144** | 0.153*** | 0.170*** | 0.193*** | 0.226** |
| **Shock = Yield shock: other crops** | 0.135*** | 0.135*** | 0.133*** | 0.131*** | 0.128*** |
| **Shock = Import price: primary agriculture** | -0.027 | -0.024 | -0.018 | -0.010 | 0.002 |
| **Shock = Import price: food** | 0.051 | 0.039 | 0.014 | -0.019 | -0.068 |
| | | | | | |
| **Diversification metric: Share in household expenditure: primary agriculture** | 0.008 | 0.017 | 0.031 | 0.094 | 0.340 |
| **Shock = Yield shock: cereals** | 0.056* | 0.059** | 0.065*** | 0.091*** | 0.192 |
| **Shock = Yield shock: vegetables and fruits** | 0.013 | 0.030 | 0.060*** | 0.191*** | 0.705*** |
| **Shock = Yield shock: other crops** | 0.093*** | 0.097*** | 0.104*** | 0.136*** | 0.262*** |
| **Shock = Import price: primary agriculture** | 0.015 | 0.012 | 0.006 | -0.019 | -0.117** |
| **Shock = Import price: food** | -0.014 | -0.012 | -0.008 | 0.006 | 0.064 |
| | | | | | |
| **Diversification metric: Share in household expenditure: processed food** | 0.051 | 0.110 | 0.160 | 0.230 | 0.330 |
| **Shock = Yield shock: cereals** | 0.165*** | 0.127*** | 0.096*** | 0.052*** | -0.012 |
| **Shock = Yield shock: vegetables and fruits** | 0.141*** | 0.158*** | 0.172*** | 0.193*** | 0.222*** |
| **Shock = Yield shock: other crops** | 0.083** | 0.107*** | 0.128*** | 0.156*** | 0.197*** |
| **Shock = Import price: primary agriculture** | -0.065** | -0.041* | -0.021 | 0.007 | 0.048* |
| **Shock = Import price: food** | 0.017 | 0.011 | 0.006 | -0.001 | -0.011 |

Notes: Own elaboration. The table shows standardized marginal effects (see equations 2 and 3 in Section 3.5).

# Table B4. Marginal Effects – Dependent Variable = Calorie Intake

| | p5 | p25 | p50 | p75 | p95 |
|---|---:|---:|---:|---:|---:|
| **Diversification metric: Share of crop production: cereals** | 0.016 | 0.094 | 0.210 | 0.350 | 0.520 |
| **Shock = Yield shock: cereals** | -0.143** | -0.145*** | -0.148*** | -0.151*** | -0.155** |
| **Shock = Yield shock: vegetables and fruits** | 0.158*** | 0.161*** | 0.165*** | 0.169*** | 0.175*** |
| **Shock = Yield shock: other crops** | 0.094*** | 0.076*** | 0.050*** | 0.019 | -0.020 |
| **Shock = Import price: primary agriculture** | -0.054* | -0.044* | -0.029 | -0.011 | 0.011 |
| **Shock = Import price: food** | -0.089*** | -0.091*** | -0.092*** | -0.095*** | -0.097*** |
| | | | | | |
| **Diversification metric: Share of crop production: vegetables and fruits** | 0.150 | 0.310 | 0.530 | 0.670 | 0.900 |
| **Shock = Yield shock: cereals** | -0.165* | -0.158*** | -0.147*** | -0.141*** | -0.129 |
| **Shock = Yield shock: vegetables and fruits** | 0.074 | 0.115*** | 0.171*** | 0.206*** | 0.265*** |
| **Shock = Yield shock: other crops** | 0.171*** | 0.114*** | 0.037** | -0.012 | -0.093* |
| **Shock = Import price: primary agriculture** | -0.064 | -0.047 | -0.023 | -0.008 | 0.017 |
| **Shock = Import price: food** | -0.147*** | -0.123*** | -0.089*** | -0.068*** | -0.034 |
| | | | | | |
| **Diversification metric: Share of Imports in domestic use: primary agriculture** | 0.013 | 0.062 | 0.170 | 0.330 | 0.620 |
| **Shock = Yield shock: cereals** | -0.187*** | -0.178*** | -0.157*** | -0.127*** | -0.072 |
| **Shock = Yield shock: vegetables and fruits** | 0.201*** | 0.192*** | 0.173*** | 0.146*** | 0.095* |
| **Shock = Yield shock: other crops** | 0.040 | 0.041 | 0.044** | 0.047** | 0.053 |
| **Shock = Import price: primary agriculture** | 0.131*** | 0.093** | 0.010 | -0.112*** | -0.335*** |
| **Shock = Import price: food** | -0.129*** | -0.120*** | -0.101*** | -0.073*** | -0.021 |
| | | | | | |
| **Diversification metric: Share of Imports in domestic use: processed food** | 0.066 | 0.180 | 0.280 | 0.440 | 0.690 |
| **Shock = Yield shock: cereals** | 0.021 | -0.054 | -0.121*** | -0.228*** | -0.394*** |
| **Shock = Yield shock: vegetables and fruits** | 0.111** | 0.135*** | 0.157*** | 0.191*** | 0.245*** |
| **Shock = Yield shock: other crops** | 0.016 | 0.029 | 0.040** | 0.058** | 0.086 |
| **Shock = Import price: primary agriculture** | -0.213*** | -0.129*** | -0.056*** | 0.062* | 0.246*** |
| **Shock = Import price: food** | 0.090* | 0.008 | -0.063*** | -0.178*** | -0.357*** |
| | | | | | |
| **Diversification metric: Export share on production: primary agriculture** | 0.006 | 0.041 | 0.120 | 0.270 | 0.440 |
| **Shock = Yield shock: cereals** | -0.033 | -0.058 | -0.113** | -0.217*** | -0.336*** |
| **Shock = Yield shock: vegetables and fruits** | 0.108*** | 0.120*** | 0.148*** | 0.200*** | 0.258*** |
| **Shock = Yield shock: other crops** | 0.062*** | 0.058*** | 0.050*** | 0.034 | 0.016 |
| **Shock = Import price: primary agriculture** | -0.110*** | -0.092*** | -0.052** | 0.025 | 0.112** |
| **Shock = Import price: food** | -0.090*** | -0.091*** | -0.092*** | -0.094*** | -0.097* |
| | | | | | |
| **Diversification metric: Export share on production: processed food** | 0.007 | 0.068 | 0.190 | 0.350 | 0.590 |
| **Shock = Yield shock: cereals** | -0.268*** | -0.236*** | -0.171*** | -0.086 | 0.041 |
| **Shock = Yield shock: vegetables and fruits** | 0.194*** | 0.187*** | 0.171*** | 0.150*** | 0.119 |
| **Shock = Yield shock: other crops** | 0.064 | 0.059* | 0.048*** | 0.035* | 0.014 |
| **Shock = Import price: primary agriculture** | 0.110** | 0.073** | 0.000 | -0.095*** | -0.239*** |
| **Shock = Import price: food** | -0.237*** | -0.198*** | -0.120*** | -0.019 | 0.134* |
| | | | | | |
| **Diversification metric: Share in household expenditure: primary agriculture** | 0.008 | 0.017 | 0.031 | 0.094 | 0.340 |
| **Shock = Yield shock: cereals** | 0.175*** | 0.139*** | 0.082** | -0.178*** | -1.193*** |
| **Shock = Yield shock: vegetables and fruits** | -0.007 | 0.012 | 0.042** | 0.181*** | 0.724*** |
| **Shock = Yield shock: other crops** | 0.039** | 0.039** | 0.041*** | 0.045*** | 0.063 |
| **Shock = Import price: primary agriculture** | 0.030 | 0.024 | 0.014 | -0.031 | -0.206*** |
| **Shock = Import price: food** | -0.143*** | -0.137*** | -0.128*** | -0.088*** | 0.069 |
| | | | | | |
| **Diversification metric: Share in household expenditure: processed food** | 0.051 | 0.110 | 0.160 | 0.230 | 0.330 |
| **Shock = Yield shock: cereals** | -0.139* | -0.144*** | -0.147*** | -0.153*** | -0.160*** |
| **Shock = Yield shock: vegetables and fruits** | 0.182*** | 0.174*** | 0.167*** | 0.158*** | 0.144*** |
| **Shock = Yield shock: other crops** | 0.027 | 0.036 | 0.043*** | 0.053*** | 0.067 |
| **Shock = Import price: primary agriculture** | -0.077** | -0.052* | -0.031 | -0.001 | 0.042 |
| **Shock = Import price: food** | -0.134*** | -0.114*** | -0.097*** | -0.073*** | -0.039 |

Notes: Own elaboration. The table shows standardized marginal effects (see equations 2 and 3 in Section 3.5).